\documentclass[fleqn,usenatbib]{mnras}
\usepackage{fix-cm}

\usepackage{amssymb}
\usepackage{newtxtext,newtxmath}

\usepackage[T1]{fontenc}

\DeclareRobustCommand{\VAN}[3]{#2}
\let\VANthebibliography\thebibliography
\def\thebibliography{\DeclareRobustCommand{\VAN}[3]{##3}\VANthebibliography}

\usepackage{graphicx}	
\usepackage{amsmath}
\usepackage{lastpage}
\usepackage{tablefootnote}
\usepackage{tablefootnote}
\usepackage{tabularx}
\usepackage{bm}
\usepackage[normalem]{ulem}
\newcommand{\deleted}[1]{}
\usepackage{hyperref}
\usepackage{xcolor}
\definecolor{orcidlogocol}{HTML}{A6CE39}
\usepackage{orcidlink}
\newcommand{\orcid}[1]{\orcidlink{#1}}
\title[Extragalactic Novae with BlackGEM]{The Nova Population in Centaurus A: An Intrinsic Rate from Six New Discoveries with BlackGEM}

\author[M. Mlangeni et al.]{
Moses~Mlangeni$^{1,2}$\orcid{0000-0002-8366-4683}\thanks{E-mail: m.mlangeni@blackgem.org},
Simone Scaringi$^{4,5}$\orcid{0000-0001-5387-7189},
Paul~J.~Groot$^{1,2,3}$\orcid{0000-0001-5788-8627},
Steven~Bloemen$^{3}$\orcid{0000-0002-6636-921X},
Paul~Vreeswijk$^{3}$, \newauthor
Dani{\"e}lle~L.~A.~Pieterse$^{3}$\orcid{0000-0003-3114-2733},
Jan~C.~J.~van Roestel$^{6}$\orcid{0000-0002-2626-2872},
Hugo~Tranin$^{8}$\orcid{0000-0001-6314-8131},
Gavin~Ramsay$^{7}$\orcid{0000-0001-8722-9710}
\\
$^{1}$Department of Astronomy, University of Cape Town, Private Bag X3, Rondebosch 7701, South Africa\\
$^{2}$South African Astronomical Observatory, P.O. Box 9, Observatory, 7935, South Africa\\
$^{3}$Department of Astrophysics/IMAPP, Radboud University, P.O. Box 9010, 6500 GL, Nijmegen, The Netherlands\\
$^{4}$Centre for Extragalactic Astronomy, Department of Physics, Durham University, South Road, Durham, DH1 3LE, UK\\
$^{5}$INAF -- Osservatorio Astronomico di Capodimonte, Salita Moiariello 16, I-80131 Napoli, Italy \\
$^{6}$Institute of Science and Technology Austria, Am Campus 1, 3400 Klosterneuburg, Austria, AT\\
$^{7}$Armagh Observatory and Planetarium, College Hill, Armagh, BT61 9DG, Northern Ireland, UK \\
$^{8}$Institut de Ciències del Cosmos (ICCUB), Universitat de Barcelona (UB), Barcelona, Spain
}

\date{Accepted XXX. Received YYY; in original form ZZZ}

\pubyear{\the\year{}}

\begin{document}
\label{firstpage}
\pagerange{\pageref{firstpage}--\pageref{LastPage}}
\maketitle

\begin{abstract}
The rate at which classical novae erupt in a galaxy is a direct tracer of its underlying accreting white dwarf population, encoding information about the host's stellar age, mass, and star formation history. Robust, spectroscopically classified nova rates are essential for testing binary population synthesis predictions, yet remain scarce outside the Local Group. We report the discovery and characterisation of six classical novae in NGC\,5128 (Centaurus~A), AT\,2024aeql, AT\,2024aifk, AT\,2025dhz, AT\,2025guz, AT\,2025nok, and AT\,2025rza, identified with the BlackGEM telescope array and independently detected by GOTO and ATLAS. Four of the six have measured decline times $t_2 = 7.3$--$19.5$\,d, spanning the fast and moderately fast speed classes; all six light curves are morphologically smooth. Publicly available classification spectra from the Transient Name Server confirm the three spectroscopically observed novae (AT\,2024aeql, AT\,2025dhz, AT\,2025nok) as Fe\,\textsc{ii}-type, with H$\alpha$ ejecta velocities of 700--780\,km\,s$^{-1}$. The remaining three are identified as novae on photometric and environmental grounds. Using a Monte Carlo detection-efficiency simulation applied to the BlackGEM survey schedule, we derive a cadence- and depth-corrected observed nova rate of $R_{\rm obs} =$ $7.9^{+4.7}_{-3.1}$\,yr$^{-1}$ and, after correcting for spatial incompleteness and dust-lane obscuration, infer an intrinsic rate of $R_{\rm intrinsic} \approx$ $28^{+17}_{-11}$\,yr$^{-1}$. The resulting luminosity-specific nova rate, $\nu_K =$ $5.5^{+3.3}_{-2.2}$\,yr$^{-1}$ per $10^{10}\,L_{K,\odot}$, is consistent with the earlier results for NGC\,5128. No nova coincides with a known globular cluster.
\end{abstract}

\begin{keywords}
novae, cataclysmic variables -- galaxies: individual: NGC~5128 -- methods: observational
\end{keywords}

\section{Introduction}
\label{sec:intro}
Classical novae are thermonuclear eruptions on the surfaces of accreting white dwarfs in close binary systems (for reviews see \citealt{Bode2008}; \citealt{2020A&ARv..28....3D}; \citealt{Chomiuk2021}). A landmark in the extragalactic study of novae came when \citet{Hubble1929} identified individual nova outbursts in M\,31. In the century since, novae have come to be understood as tracers of binary star populations, contributors to the chemical enrichment of galaxies, and, in certain configurations, distance indicators. Historically, this use has relied on the maximum-magnitude versus rate-of-decline (MMRD) relation; however, calibrations based on \textit{Gaia} parallaxes show large scatter about this relation \citep{Schaefer2018, 2020A&ARv..28....3D}, and surveys of M\,31 and M\,87 have revealed a population of faint, fast novae that lie well away from it \citep{Kasliwal2011, Shara2017}.

The underlying mechanism driving a nova outburst is a thermonuclear runaway (TNR) in the hydrogen-rich envelope of an accreting white dwarf (WD) \citep{Starrfield1972, Prialnik1986}. Material transferred from a companion star via Roche lobe overflow accumulates on the WD surface until the base of the accreted layer reaches the critical pressure and temperature for runaway nuclear burning. The result is the rapid ejection of the envelope at velocities of hundreds to several thousand~km\,s$^{-1}$, driving luminosities that can approach or exceed the Eddington limit for days to months \citep{Bode2008, Chomiuk2021}. The nova rate in a given stellar system is a direct reflection of the underlying population of accreting WD binaries and is therefore sensitive to the age, mass, and star formation history of the host \citep{Yungelson1997, 2016ApJ...817...69N, Chomiuk2021}.

The optical spectroscopic evolution of a nova outburst provides a powerful diagnostic of the physical conditions within the expanding ejecta and of the properties of the underlying binary system. In the early fireball phase, spectra are dominated by a blue continuum with broad P~Cygni profiles in the hydrogen Balmer series and Fe\,\textsc{ii} multiplets, the latter prominent in slower novae whose optically thick ejecta are of lower ionisation; the Fe\,\textsc{ii} lines reflect the excitation conditions in the ejecta, not an enhanced iron abundance \citep{Williams1992, Shore2012}. As the ejecta expand and the pseudo-photosphere recedes, He\,\textsc{i} and He\,\textsc{ii} lines emerge alongside high-ionisation nitrogen features, N\,\textsc{ii} and N\,\textsc{iii}, in hotter systems, forming the basis of the He/N spectroscopic class \citep{Williams1992}. Fe\,\textsc{ii} novae tend to be slower and are generally associated with less massive WDs in longer-period systems, whereas He/N novae are typically faster and found in systems with more massive WDs \citep{Chomiuk2021}. However, \citet{Aydi2024} demonstrated that the spectroscopic class can evolve over the course of a single eruption; in the present work, each nova has a single spectroscopic epoch, and our classifications should be interpreted in this context. Ejecta expansion velocities, measured from the FWHM of emission lines, serve as a further diagnostic of the TNR energetics and constrain the WD mass \citep{Livio1992, Aydi2020}.

The study of novae in external galaxies offers several decisive advantages over Galactic surveys. Milky Way nova samples are incomplete: dust extinction in the Galactic Plane suppresses the detection of a substantial fraction of all outbursts \citep{Shafter2017}, and individual distance uncertainties further complicate the derivation of absolute properties. An extragalactic survey places all novae at a common distance and permits spatially uniform coverage of an entire stellar system. M\,31 has historically served as the benchmark for such work \citep{Arp1956, Capaccioli1989, Darnley2006, Shafter2011}, but significant surveys have since been conducted in M\,51, M\,87 and M\,101 \citep{Shafter2000} and the Magellanic Clouds \citep{Mroz2016}. The standard metric for comparing nova rates across galaxies of different sizes is the luminosity-specific nova rate, $\nu_K$, defined as the number of nova eruptions per year per $10^{10}\,L_{K,\odot}$ of host $K$-band luminosity \citep{DellaValle1994, Williams2004}. Early-type, low star formation rate systems exhibit systematically higher values of $\nu_K$ than spirals \citep{DellaValle1994, Williams2004}, consistent with binary population synthesis predictions \citep{Yungelson1997}.

Centaurus~A (NGC\,5128) presents a uniquely compelling environment for extragalactic nova science. It is the nearest giant elliptical galaxy and one of the most extensively studied systems in the Local Volume \citep{Harris2010}. Its distinctive optical morphology, a smooth elliptical body bisected by a prominent dust lane, reflects a relatively recent merger with a gas-rich companion \citep{Baade1954, Rejkuba2011}. NGC\,5128 also hosts a globular cluster (GC) system, comprising several thousand confirmed members \citep{Harris2010, Woodley2010}. These properties together make Cen\,A an ideal system in which to address open questions at the intersection of nova demographics and stellar populations: how does the nova rate behave in a galaxy dominated by an old, metal-rich stellar population? Do novae associated with GCs differ in their photometric or spectroscopic properties from those in the field, as might be expected given the enhanced binary formation efficiency in dense cluster environments \citep{Knigge2011}? And how does the specific nova rate in NGC\,5128 compare with M\,31 and other well-characterised systems across the Hubble sequence?

The only prior dedicated nova survey of NGC\,5128 was carried out by \citet{Ciardullo1990}, who monitored the galaxy with H$\alpha$ CCD imaging over the period 1985--1989 and detected 16 novae, 12 of which formed a statistically complete sample unaffected by the dust lane. Normalised to the $K$-band luminosity, they derived $\nu_K = 4.2$\,yr$^{-1}$ per $10^{10}\,L_{K,\odot}$, virtually identical to the rate measured in the bulge of M\,31, leading the authors to conclude that $\nu_K$ is broadly independent of galaxy luminosity, colour, or Hubble type. That study was necessarily constrained by its sparse cadence (seven epochs in five years), and no spectroscopic observations were obtained for any of the detected events. We note that \citet{2020MNRAS.494L...1S} recently demonstrated that novae can be recovered serendipitously via their broad H$\alpha$ emission in archival integral-field spectroscopy of nearby early-type galaxies, though NGC 5128 was not among the galaxies searched and no dedicated, wide-field monitoring campaign of this kind has yet been undertaken for this system.

Here we present the discovery and characterisation of six classical novae in Cen\,A, all reported to the IAU Transient Name Server\footnote{\url{https://www.wis-tns.org}} (TNS). Multi-band light curves are used to measure photometric decline rates and characterise the colour evolution of each outburst, and together with the spectroscopic classifications these form the basis of our derivation of the nova rate in NGC\,5128. A sample of six novae imposes inherent statistical limitations on the precision of derived population quantities, particularly the nova rate; these uncertainties are discussed explicitly in Section~\ref{sec:rate}. Throughout this paper we adopt a distance to NGC\,5128 of $3.8\pm0.1$\,Mpc, corresponding to a distance modulus of $(m-M)_0 = 27.89\pm0.06$\,mag \citep{Harris2010}.

\section{Observations and Data Reduction}
\label{sec:obs}
\subsection{Discovery and Photometric Survey Facilities}
\label{sec:obs_phot}

The discoveries reported here were made by three independent surveys. BlackGEM photometry was obtained and reduced by our team; Gravitational-wave Optical Transient Observer (GOTO) photometry was provided by the GOTO collaboration; Asteroid Terrestrial-impact Last Alert System (ATLAS) photometry was retrieved from the public ATLAS Forced Photometry Server; and all spectra are public classification spectra obtained by other teams and retrieved from the TNS (Section~\ref{sec:spec}). None of the spectra were obtained by us.

\subsubsection{BlackGEM}
\label{sec:blackgem}

The primary photometric dataset for this paper was obtained with BlackGEM \citep{Groot_2024}, an array of three 65-cm optical telescopes located at ESO La\,Silla Observatory, Chile ($\delta \approx -29\degr$). Each unit telescope employs an $f/5.5$ modified Dall-Kirkham optical design and a 110-megapixel STA1600 CCD detector, providing an instantaneous field of view of 2.7\,deg$^2$ sampled at $0\farcs564$\,pixel$^{-1}$; the combined three-telescope array covers 8.1\,deg$^2$ simultaneously. The filter set consists of an optimised Sloan-like system supplemented by a wider-band BG-$q$ filter (440--720\,nm), which was used for the majority of nova detections and monitoring in this work. Science operations commenced on 2023 April 1. BlackGEM monitors NGC\,5128 as part of its Local Transient Survey; its southern-hemisphere location gives it privileged access to Cen\,A at $\delta \approx -43\degr$, largely unobservable from major northern-hemisphere facilities. Transients are identified via automated real-time difference imaging against a deep reference frame, with detections broadcast immediately to a classification pipeline.

\subsubsection{GOTO}
\label{sec:goto}

The Gravitational-wave Optical Transient Observer \citep[GOTO;][]{Steeghs2022,2024SPIE13094E..1XD} is a wide-field robotic telescope network. Each GOTO mount carries eight 40-cm unit telescopes on a shared mount, providing a combined field of view of 40\,deg$^2$. The network comprises two nodes: GOTO-N at the Roque de los Muchachos Observatory, La Palma, and GOTO-S at Siding Spring Observatory, Australia. Sky coverage of NGC\,5128 is provided by the GOTO-S node. Observations are taken in the broadband $L$ filter (400--700\,nm) and transients are identified via automated difference imaging.

\subsubsection{ATLAS}
\label{sec:atlas}

The Asteroid Terrestrial-impact Last Alert System \citep[ATLAS;][]{Tonry2018} is a quadruple 0.5-m telescope system with units at Haleakala and Mauna Loa (Hawaii), El Sauce (Chile), and Sutherland (South Africa), providing near-daily all-sky coverage. ATLAS operates in two broadband filters: cyan ($c$; 420--650\,nm) and orange ($o$; 560--820\,nm).

\subsection{Discovery Summary}
\label{sec:discovery}

Table~\ref{tab:discovery} summarises the discovery circumstances for each nova, drawn from the TNS discovery reports. All six novae are detected in BlackGEM monitoring data in at least two epochs and form the sample used to derive the nova rate in Section~\ref{sec:rate}. AT\,2024aeql was first detected by GOTO, 1.7\,d before BlackGEM, but was first reported to the TNS by BlackGEM \citep{Tranin2024TNS, Scaringi2024AN}. AT\,2025dhz and AT\,2025nok were first reported by ATLAS \citep{Tonry2025TNSa, Tonry2025TNSb}, although the earliest detection of AT\,2025dhz is in BlackGEM data, 18\,h before the first ATLAS detection. The remaining three, AT\,2024aifk, AT\,2025guz and AT\,2025rza, were both first detected and first reported by BlackGEM \citep{Mlangeni2025, Groot2025TNSa, Groot2025TNSb}.

We draw particular attention to AT\,2024aifk, for which the TNS discovery report was submitted by BlackGEM on 2025 March 17, more than 13 months after the archival observation date of 2024 January 19. This object was identified during a retrospective search of BlackGEM data and reported belatedly; the discovery date in Table~\ref{tab:discovery} refers to the epoch of the original BlackGEM detection.

All events were identified as lying within the projected extent of NGC\,5128 (within $\approx 9$\,arcmin, or $\approx 10.0$\,kpc, of the
nucleus) and were assessed as nova candidates at or within one day of discovery except AT2024aifk. We note that AT\,2025dhz received a TNS classification of NA/Unknown \citep{2025TNSCR.905....1C}. As this paper represents the first formal reclassification, we classify it as a classical nova on the basis of Fe\,\textsc{ii} multiplets and broad hydrogen Balmer emission with expansion velocities of (H$\alpha$ FWHM $\approx 1400$\,km\,s$^{-1}$; Section~\ref{sec:spec}).

\begin{table*}
\centering
\small
\caption{Discovery summary for the six novae in NGC\,5128. Coordinates are J2000. Discovery dates refer to the epoch of the first detection image recorded in the TNS discovery reports; for AT\,2024aifk this predates the TNS submission by 13 months (see text).}
\label{tab:discovery}
\setlength{\tabcolsep}{5pt}
\begin{tabular*}{\textwidth}{@{\extracolsep{\fill}}lcccccc@{}}
\hline
AT name & RA & Dec & Discovery date (UT) & Disc.\ mag (AB) & Filter & First detected \\
\hline
AT\,2024aeql & 13:25:15.40 & $-42$:58:33.8 & 2024-12-21 & $19.24 \pm 0.19$ & $L$ & GOTO \\
AT\,2024aifk & 13:25:18.57 & $-43$:01:29.8 & 2024-01-19 & $19.92 \pm 0.14$ & BG-$q$ & BlackGEM \\
AT\,2025dhz & 13:26:06.25 & $-42$:58:32.5 & 2025-03-04 & $19.36 \pm 0.20$ & cyan & ATLAS \\
AT\,2025guz & 13:25:54.96 & $-43$:06:03.4 & 2025-04-05 & $20.14 \pm 0.15$ & BG-$q$ & BlackGEM \\
AT\,2025nok & 13:24:57.73 & $-43$:01:42.7 & 2025-06-14 & $18.71 \pm 0.10$ & orange & ATLAS \\
AT\,2025rza & 13:25:08.95 & $-43$:02:44.4 & 2025-07-22 & $19.42 \pm 0.11$ & BG-$q$ & BlackGEM \\
\hline
\end{tabular*}
\end{table*}

\subsection{Photometric Data Reduction}
\label{sec:phot_reduction}

For all three facilities, nova photometry was extracted using difference imaging. Reference frames were constructed from deep co-additions of archival images of the NGC\,5128 field taken prior to the outbursts, and difference images were produced by subtracting the appropriately scaled and PSF-matched reference from each science frame. Point-source photometry was then performed on the residual images, avoiding contamination from the bright, spatially structured background of the host galaxy.

For BlackGEM, difference imaging and photometric extraction operate within the standard real-time BlackGEM pipeline \citep{Groot_2024}, with calibration against sources in the Gaia Data Release 3 \citep[Gaia~DR3;][]{GaiaDR3_2023} catalogue. GOTO photometry was extracted using the facility pipeline, with astrometric and photometric calibration likewise tied to Gaia~DR3 \citep[GOTO;][]{lyman2026gravitationalwaveopticaltransientobserver}. ATLAS photometry was extracted using the ATLAS facility pipeline \citep[ATLAS;][]{2020PASP..132h5002S}, with astrometric and photometric calibration tied to the ATLAS Refcat2 all-sky reference catalogue, itself anchored to Gaia Data Release 2 \citep{2018ApJ...867..105T}. Discovery magnitudes in Table~\ref{tab:discovery} are in the AB system in the native filter of the discovering facility. No cross-system colour transformation has been applied; light curves from different facilities are presented separately in their native filter systems in Section~\ref{sec:lcs}.

\subsection{Spectroscopic Observations}
\label{sec:spec_obs}

Optical spectroscopic follow-up was obtained for three of the six novae:
AT\,2024aeql, AT\,2025dhz, and AT\,2025nok. These are not observations
from our own programme; the spectra were retrieved from the TNS, where
they had been obtained and reduced by the original observing teams (see
below). The remaining three novae (AT\,2024aifk, AT\,2025guz, and
AT\,2025rza) have no spectroscopic observations. AT\,2024aifk had
already faded beyond the spectroscopic limit of available facilities by
the time of TNS reporting in 2025 March. AT\,2025guz and AT\,2025rza
both declined by more than 2\,mag within 5 days of discovery,
precluding spectroscopic follow-up.

Classification spectra for AT\,2024aeql and AT\,2025nok were obtained
through the ePESSTO$+$ programme using EFOSC2 on the NTT
\citep{Vassallo2024,Pessi2025}. AT\,2024aeql was observed with grism
\#11 and a $1\farcs0$ slit, providing wavelength coverage of
approximately 3345--7470\,\AA\ at a spectral resolution of
$R \approx 360$. AT\,2025nok was observed with grism \#13 and a
$1\farcs0$ slit, providing wavelength coverage of approximately
3650--9250\,\AA\ at a spectral resolution of $R \approx 300$. The
retrieved FITS products additionally include a per-pixel flux
uncertainty spectrum, propagated through the ePESSTO$+$ extraction
pipeline.

The spectrum of AT\,2025dhz was obtained with the Goodman High
Throughput Spectrograph \citep[Goodman HTS;][]{Clemens2004} on the
4.1-m SOAR telescope at Cerro Pach\'on, Chile, one day after discovery,
by \citet{2025TNSCR.905....1C} as part of their TNS classification report.
Unlike the ePESSTO$+$ products described above, the publicly available
reduction of this spectrum does not include a per-pixel uncertainty
array. Table~\ref{tab:spectra} summarises all spectroscopic
observations.

\begin{table*}
\centering
\small
\caption{Summary of spectroscopic observations. Phase is given in days relative to the TNS discovery date. AT\,2024aifk, AT\,2025guz, and AT\,2025rza have no spectroscopic observations (see text).}
\label{tab:spectra}
\setlength{\tabcolsep}{4pt}
\begin{tabular*}{\textwidth}{@{\extracolsep{\fill}}lcccccccc@{}}
\hline
Nova & Facility/Inst. & Date (UT) & Exp. (s) & Phase (d) & S/N & Grism & Slit & $R$ \\
\hline
AT\,2024aeql & NTT/EFOSC2 & 2024-12-24 & 1799 & $+3$ & 6 & \#11 & $1\farcs0$ & 360 \\
AT\,2025dhz & SOAR/Goodman & 2025-03-05 & 960 & $+1$ & 7 & --- & --- & --- \\
AT\,2025nok & NTT/EFOSC2 & 2025-06-16 & 1800 & $+2$ & 6 & \#13 & $1\farcs0$ & 300 \\
\hline
\end{tabular*}
\vspace{1mm}
\begin{minipage}{\textwidth}
\footnotesize
\textit{Note.} The exposure time for AT\,2024aeql (1799\,s) is the value recorded by the EFOSC2 instrument control system. S/N is reported per pixel in the continuum region around H$\alpha$, excluding the line core, estimated using a median absolute deviation (MAD)-based noise estimator. Grism, slit width, and spectral resolution are not reported for AT\,2025dhz, as this information is not stated in the original SOAR/Goodman classification report \citep{2025TNSCR.905....1C}.
\end{minipage}
\end{table*}
\subsection{Extinction Correction}
\label{sec:extinction}

All photometry and spectra are corrected for Galactic foreground extinction along the line of sight to NGC\,5128. We adopt the dust map of \citet{SchlegelFinkbeiner1998} as recalibrated by \citet{Schlafly2011}, which gives $E(B-V) = 0.107$\,mag towards Cen\,A. Extinction in each bandpass was computed using the \citet{Fitzpatrick1999} reddening law with $R_V = 3.1$, yielding $A_g = 0.36$\,mag, $A_r = 0.25$\,mag, $A_i = 0.19$\,mag, and $A_q \approx 0.28$\,mag for the BG-$q$ band. The same reddening law gives
$A_u = 0.52$\,mag and $A_z = 0.15$\,mag for the remaining BlackGEM bands, and $A_c = 0.34$\,mag, $A_o = 0.24$\,mag, and $A_L = 0.34$\,mag for the ATLAS cyan/orange and GOTO $L$ bands respectively, using effective wavelengths of 533\,nm and 679\,nm for ATLAS $c$/$o$ and 535.5\,nm for GOTO $L$. The \citet{Schlafly2011} recalibration carries a typical uncertainty of $\approx 10$ per cent in $E(B-V)$, i.e. $\pm0.01$\,mag towards Cen\,A, which corresponds to $\pm0.03$\,mag in $A_q$. This is negligible compared with our photometric uncertainties. We do not correct for extinction within NGC\,5128. None of the six novae lies on the dust lane, and their $q-i$ colours at first detection ($\lesssim 0.1$\,mag; Section~\ref{sec:lcs_colour}) are close to those expected for novae near maximum light. With the adopted reddening law, an additional internal $A_V = 0.5$\,mag would redden $q-i$ by $\approx 0.14$\,mag and dim the $q$ band by $\approx 0.4$\,mag. Internal extinction of this order cannot be excluded for individual objects. Its effect would be to make our peak absolute magnitudes too faint and our intrinsic rate (Section~\ref{sec:intrinsic_rate}) a slight underestimate.

\section{Light Curves}
\label{sec:lcs}
\subsection{Photometric Baseline and Data Overview}
\label{sec:lcs_overview}

\begin{figure*}
    \centering
    \includegraphics[width=\textwidth,height=0.90\textheight,keepaspectratio]{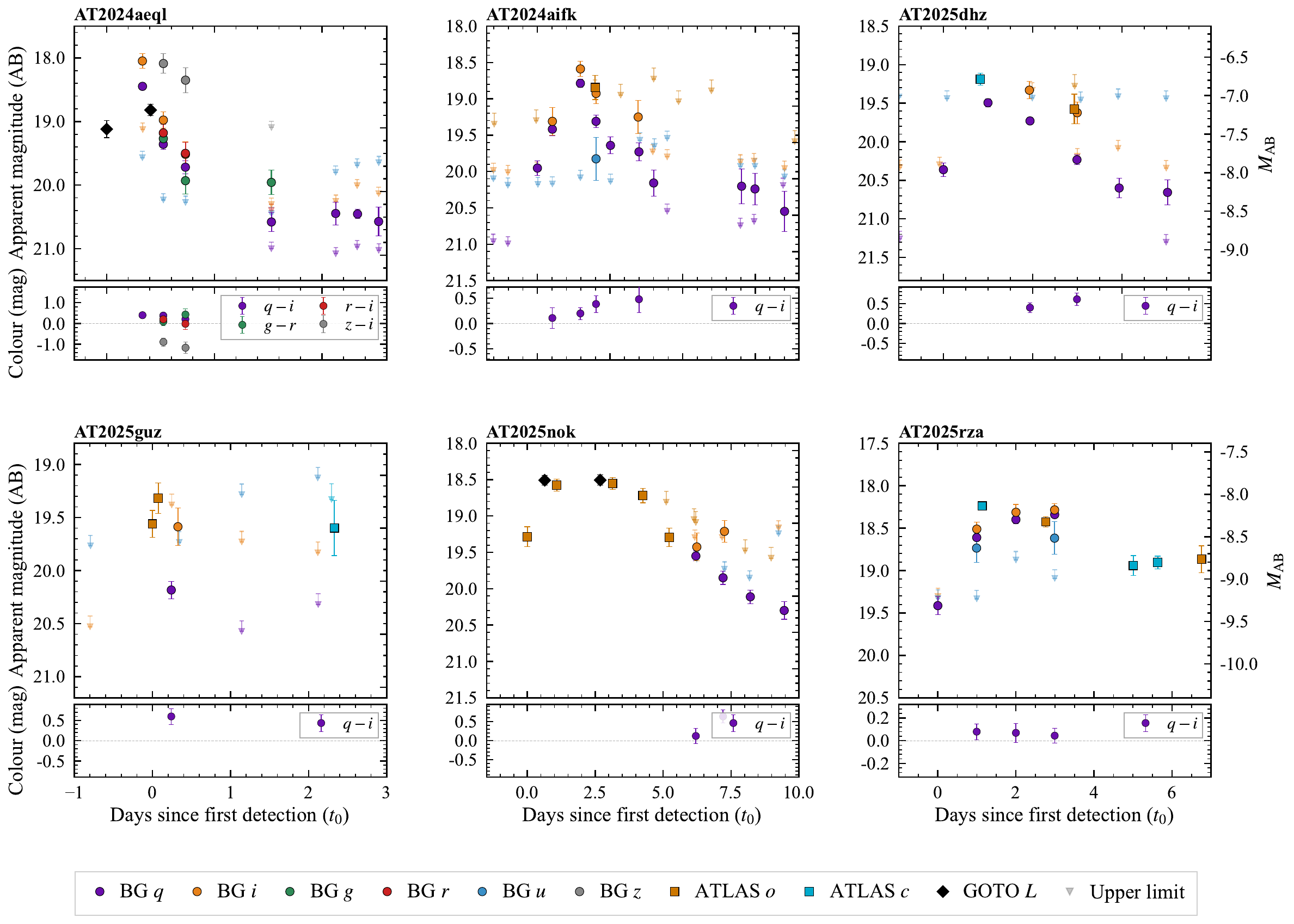}
    \caption{Multi-band light curves of the six classical novae discovered in
    NGC\,5128 (Centaurus~A) by BlackGEM, ATLAS, and GOTO. Each panel shows apparent
    magnitude (left ordinate) and absolute magnitude (right ordinate, adopting
    $(m-M)_0 = 27.89$; \citealt{Harris2010}) as a function of days since first
    detection, $t_0$ (Table~\ref{tab:declines}). Filled symbols with error bars are
    nightly-binned detections (weighted mean per filter per night): circles for
    BlackGEM ($q$\,=\,purple, $i$\,=\,orange, $g$\,=\,green, $r$\,=\,red,
    $u$\,=\,blue, $z$\,=\,grey), squares with black edges for ATLAS
    ($o$\,=\,dark orange, $c$\,=\,teal), and diamonds for GOTO ($L$\,=\,black).
    Downward-pointing triangles with upward error bars indicate $5\sigma$ upper
    limits (deepest per night); the upward bar shows the $1\sigma$ uncertainty on
    the limiting magnitude depth. All magnitudes are in the AB system. Panels are
    ordered by discovery date. Lower sub-panels show colour indices
    ($q-i$, $g-r$, $r-i$, $z-i$ where available) computed from
    nightly-binned magnitudes in simultaneously observed bands (within
    0.5\,d of each other); the dashed line marks zero colour.}
    \label{fig:lcs}
\end{figure*}

Light curves for all six novae are presented in Figure~\ref{fig:lcs}. BlackGem multi-band photometry and ATLAS cyan ($c$) and orange ($o$) forced-photometry detections are included for all six novae. GOTO $L$-band detections are available for AT\,2024aeql, AT\,2025nok, and AT\,2025rza; in the case of AT\,2024aeql, the GOTO detection predates the BlackGEM discovery epoch by approximately two days, providing a rare pre-peak photometric baseline. Photometry from all surveys is nightly binned (weighted mean within each filter per night) prior to plotting.

For four of the six novae (AT\,2024aeql, AT\,2024aifk, AT\,2025nok, and AT\,2025rza),
the peak magnitude is directly observed from the light curve. For AT\,2025dhz and
AT\,2025guz, the peak epoch is estimated from the last ATLAS or BlackGEM non-detection
limit, which constrains the rise to within one day of the first detection; in both cases
we adopt the first detection epoch as the peak. All six light curves show monotonically
declining behaviour with no evidence of plateaus, cusps, oscillations, or secondary
maxima; we therefore classify all as morphological class~S (smooth) in the scheme of
\citet{Strope2010}.

\subsection{Decline Rate Measurements}
\label{sec:lcs_declines}

Decline rates are characterised by $t_2$, the time in days for a nova to fade by
2\,mag from maximum light \citep{1957gano.book.....G}. Following the methodology of
\citet{2024ApJS..272...28C}, we fit a broken linear model to the post-peak light curve in the best-sampled band for each nova. The model consists of two linear segments with slopes
$f_1$ and $f_2$ on either side of a break time $t_\mathrm{break}$, with the
zero-point constrained to pass through the observed peak magnitude, the same anchoring
convention adopted by \citet{2024ApJS..272...28C}. The break time is determined by minimising $\chi^2$ over a grid of candidate break times. Formal uncertainties on $t_2$ are
propagated analytically from the covariance of the fitted slopes. Where the post-peak
baseline is insufficient for a reliable fit ($ \mathrm{<} 3 $ post-peak detections), $t_2$
is quoted as a strict lower limit.

\begin{figure*}
    \centering
    \includegraphics[width=\textwidth]{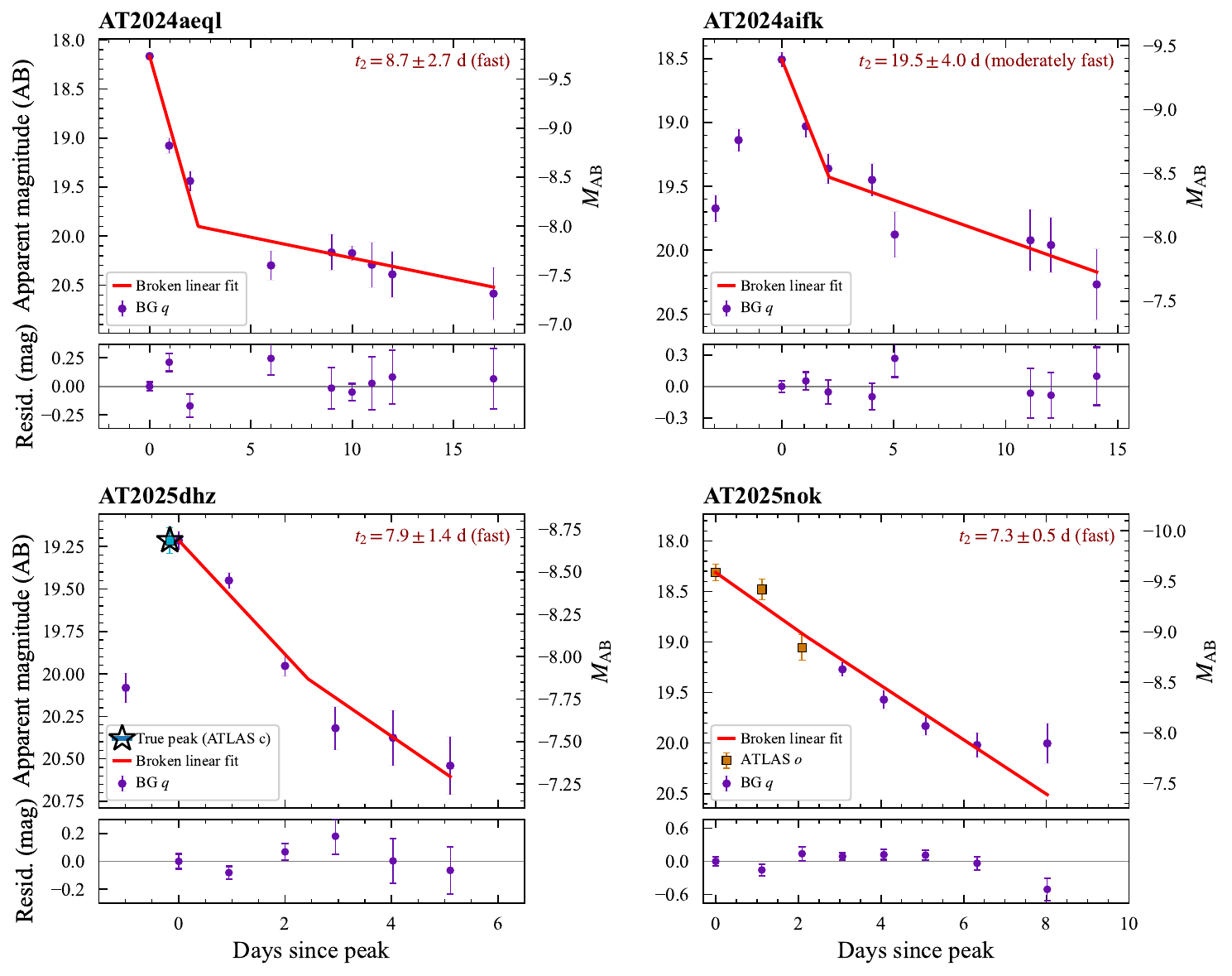}
    \caption{Broken linear decline-rate fits for the four novae with measurable $t_2$. Each panel shows the post-peak
    light curve (filled circles: BG-$q$, purple; ATLAS-$o$, dark orange squares;
    ATLAS-$c$, teal squares) with the best-fitting broken linear model (solid red line)
    anchored to the observed peak magnitude. The dotted horizontal line marks
    $m_\mathrm{peak} + 2$\,mag; the vertical dashed line marks $t_2$, the epoch at
    which the fit crosses this level. Lower sub-panels show residuals from the fit with
    error bars. Pre-peak detections are shown at reduced
    opacity for context. Fit parameters ($f_1$, $t_\mathrm{break}$, $f_2$, $t_2$) are
    given in Table~\ref{tab:declines} and discussed in Section~\ref{sec:lcs_declines}.}
    \label{fig:t2fits}
\end{figure*}

Of the six novae, four yield a measured $t_2$: AT\,2025nok
($7.3 \pm 0.5$\,d), AT\,2025dhz ($7.9 \pm 1.4$\,d), AT\,2024aeql
($8.7 \pm 2.7$\,d), and AT\,2024aifk ($19.5 \pm 4.0$\,d); these four
are additionally classified as ``Break'' (clear two-slope structure)
following the morphological scheme of \citet{2024ApJS..272...28C}. Three of these fall in the fast speed class ($t_2 < 10$\,d) and one, AT\,2024aifk, in the moderately fast class ($10 < t_2 < 25$\,d), in the simplified three-class scheme of \citet{1957gano.book.....G}. The two remaining novae (AT\,2025guz and AT\,2025rza) have insufficient post-peak coverage and are treated as lower limits. No $t_3$ values are measurable for any nova in this sample due to
insufficient survey depth or duration. Results are summarised in
Table~\ref{tab:declines} and the fits are shown in Figure~\ref{fig:t2fits}.

All our photometric bands except ATLAS $c$ include H$\alpha$. Because H$\alpha$ emission persists while the continuum fades, decline times measured in these bands will be systematically longer than continuum-dominated (e.g. $V$-band) values. Using the H$\alpha$ equivalent widths in Table~\ref{tab:spectroscopy} ($-20$ to $-80$\,\AA\ at $+1$ to $+3$\,d), we estimate that H$\alpha$ contributes $\lesssim 0.03$\,mag to the BG-$q$ flux near peak, rising to at least $\approx 0.05$--$0.2$\,mag two magnitudes below peak, and more if the H$\alpha$ equivalent width grows faster than the continuum fades, as is common in the weeks after maximum. This lengthens $t_2$ by at least a few days for the novae with the shallowest late decline (AT\,2024aeql, AT\,2024aifk; $f_2 \approx 0.04$--$0.06$\,mag\,d$^{-1}$) and by of order a day for the others. Our $t_2$ values should therefore be read as upper limits on continuum decline times: in a $V$-band sense these novae are likely faster than quoted, and AT\,2024aifk may belong to the fast rather than the moderately fast class. The effect on the derived nova rate is discussed in Section~\ref{sec:disc_limits}.

\begin{table*}
\centering
\small
\caption{Peak magnitudes, decline rates, and projected radii for the six classical novae in NGC\,5128.
    The ``Filter'' column lists the survey and band with the single brightest detection
    across all available photometry for that nova. Peak apparent magnitudes
    are in the AB system; $t_0$ is the MJD of first detection
    across all surveys. The ``Peak'' column indicates whether the peak was
    observed or estimated from the nearest non-detection limit
    (``Near-peak''). Speed classes follow
    \citet{1957gano.book.....G}: fast ($t_2 < 10$\,d), moderately fast
    ($10$--$25$\,d), slow ($>25$\,d). $r_\mathrm{proj}$ is the projected radius from
    the nucleus of NGC\,5128.}
\label{tab:declines}
\setlength{\tabcolsep}{3pt}
\begin{tabular*}{\textwidth}{@{\extracolsep{\fill}}lccccccccc}
\hline
Nova & $t_0$ (MJD) & Filter & $m_\mathrm{peak}$ (AB) & $M_\mathrm{peak}$ & Peak
     & $t_2$ (d) & Speed class & Morph. & $r_\mathrm{proj}$ (kpc) \\
\hline
AT\,2024aeql & 60667.35 & BG $i$ & $17.86 \pm 0.12$ & $-10.03 \pm 0.13$ & Observed & $8.7 \pm 2.7$ & Fast & Break & $3.78$ \\
AT\,2024aifk & 60328.86 & BG $i$ & $18.40 \pm 0.11$ & $-9.49 \pm 0.12$ & Observed & $19.5 \pm 4.0$ & Moderately fast & Break & $1.87$ \\
AT\,2025dhz & 60738.09 & ATLAS $c$ & $18.85 \pm 0.08$ & $-9.04 \pm 0.10$ & Near-peak & $7.9 \pm 1.4$ & Fast & Break & $8.32$ \\
AT\,2025guz & 60770.04 & ATLAS $o$ & $19.32 \pm 0.13$ & $-8.57 \pm 0.14$ & Near-peak & $>2$ & --- & --- & $7.74$ \\
AT\,2025nok & 60842.98 & GOTO $L$ & $18.17 \pm 0.07$ & $-9.72 \pm 0.09$ & Observed & $7.3 \pm 0.5$ & Fast & Break & $6.07$ \\
AT\,2025rza & 60881.98 & ATLAS $c$ & $17.90 \pm 0.05$ & $-9.99 \pm 0.08$ & Observed & $>1$ & --- & --- & $4.16$ \\
\hline
\end{tabular*}
\end{table*}

\subsection{Notes on Individual Objects}
\label{sec:lcs_individual}

\subsubsection{AT\,2024aeql}
\label{sec:lcs_aeql}

AT\,2024aeql is the best-sampled nova, with multi-band BlackGEM coverage
in $q$, $g$, $r$, $i$, and $z$ supplemented by GOTO $L$-band detections spanning
approximately 13 days from first detection. The GOTO detections beginning $\approx 2$
days before the BlackGEM peak provide a pre-peak photometric baseline for this object. The peak is observed at $i_{\mathrm{AB}} = 17.86 \pm 0.12$\, ($M_i = -10.03$) in BlackGEM; the simultaneous BG-$q$ detection yields $q_{\mathrm{AB}} = 18.17 \pm 0.04$\, ($M_q = -9.72$).
The GOTO $L$-band detection at $t_0 - 1.3$\,d gives $L = 18.63 \pm 0.18$\,
consistent with the nova rising toward peak. The broken linear fit to the BG-$q$
decline yields $t_2 = 8.7 \pm 2.7$\,d, with a break at $t_\mathrm{break} = 2.4$\,d after which the decline
shallows ($f_1 = 0.72$\,mag\,d$^{-1}$ versus
$f_2 = 0.04$\,mag\,d$^{-1}$). (AT\,2024aeql is, together with
AT\,2025rza, the most luminous nova in the sample, though AT\,2025nok
($t_2 = 7.3$\,d) is the most rapidly declining object -- decline
speed and peak luminosity are not simply correlated in this sample.)

\subsubsection{AT\,2024aifk}
\label{sec:lcs_aifk}

AT\,2024aifk was reported to the TNS with a 13-month delay relative to its
BlackGEM discovery epoch of MJD\,60328.86 (see \citealt{Mlangeni2025}). The
light curve covers approximately 15\,d of post-discovery monitoring, with the
first BlackGEM detections beginning around day $2.5$ from $t_0$ -- this gap
reflects a period of unfavourable observing conditions rather than a true
photometric gap. The peak is observed at $i_{\mathrm{AB}} = 18.40 \pm 0.11$
($M_i = -9.49$), the brightest detection across all bands for this object;
the near-simultaneous BG-$q$ detection yields $q_{\mathrm{AB}} = 18.51 \pm 0.06$
($M_q = -9.38$). ATLAS $o$-band detections at day $4.3$
($o = 18.50 \pm 0.29$) are consistent with the BG brightness at the same
epoch. The broken linear fit yields $t_2 = 19.5 \pm 4.0$\,d, with a break at
$t_\mathrm{break} \approx 2.1$\,d ($f_1 = 0.44$\,mag\,d$^{-1}$,
$f_2 = 0.06$\,mag\,d$^{-1}$). AT\,2024aifk is the slowest of the four fitted
novae, consistent with its lower luminosity relative to AT\,2024aeql.

\subsubsection{AT\,2025dhz}
\label{sec:lcs_dhz}

AT\,2025dhz has approximately seven nightly bins in BG-$q$ over five days
post-discovery, the densest early post-peak sampling in the sample. The peak
epoch is estimated from the ATLAS last non-detection on MJD\,60736.2, constraining the rise to within one day of the first ATLAS-$c$ detection at $c = 18.85 \pm 0.08$ ($M_c = -9.04$). The BG-$q$ detection at day
$0.3$ gives $q_{\mathrm{AB}} = 19.13 \pm 0.07$. The broken linear fit to
the combined BG-$q$ and ATLAS-$c$ light curve yields $t_2 = 7.9 \pm 1.4$\,d ($t_\mathrm{break} \approx 2.4$\,d; $f_1 = 0.34$\,mag\,d$^{-1}$, $f_2 = 0.22$\,mag\,d$^{-1}$). The photometric behaviour is fully consistent with a classical nova decline, supporting our spectroscopic reclassification
presented in Section~\ref{sec:spec}.

\subsubsection{AT\,2025guz}
\label{sec:lcs_guz}

AT\,2025guz is the faintest nova in the sample at peak ($o = 19.32 \pm 0.13$,
$M_o = -8.57$, ATLAS, adopting the first-detection epoch per our Near-peak
convention) and has the shortest post-peak photometric baseline, spanning
only $\approx2$\,d from first detection. The peak epoch is constrained by a
BlackGEM non-detection one day prior at $q_{\mathrm{AB}} > 20.25$. ATLAS $o$- and $c$-band
detections near day $0$--$0.5$ are consistent with the BG-$i$ discovery
magnitude. The sparse sampling prevents a decline rate measurement; we quote
$t_2 > 2$\,d as a strict lower limit.

\subsubsection{AT\,2025nok}
\label{sec:lcs_nok}

AT\,2025nok has the longest photometric baseline in the sample, with ATLAS $o$-band,
GOTO $L$-band, BG-$q$, and BG-$i$ coverage spanning approximately 10 days from first
detection. The GOTO detections at $t_0 - 0.5$\,d and $t_0 + 1.5$\,d give $L = 18.17 \pm 0.07$, consistent with near-peak brightness. The peak is observed in
ATLAS at $o = 18.31 \pm 0.08$ ($M_o = -9.58$), and the BG-$q$ detections
beginning at day $+5$ fade monotonically, confirming the post-peak decline. The broken
linear fit to the combined ATLAS-$o$ and BG-$q$ light curve yields $t_2 = 7.3 \pm 0.5$\,d ($t_\mathrm{break} \approx 2.1$\,d; $f_1 = 0.29$\,mag\,d$^{-1}$, $f_2 = 0.27$\,mag\,d$^{-1}$).

\subsubsection{AT\,2025rza}
\label{sec:lcs_rza}

AT\,2025rza has only a handful of photometric epochs, concentrated within the first day after discovery, and no baseline sufficient to confirm either the true peak epoch or a subsequent decline. The first detection is in ATLAS-$c$ ($c = 17.90 \pm 0.05$, $M_c = -9.99 \pm 0.08$), with BG-$q$ and a single GOTO $L$-band point following shortly after; none of these can be confidently ordered in brightness given their small, correlated uncertainties and near-simultaneous timing, so we do not attempt to identify a ``true'' peak band. Because the available post-discovery points are too sparse and too closely spaced in time to distinguish a genuine decline from measurement scatter, we do not treat this light curve as constraining a decline rate: we quote $t_2 > 1$\,d as a strict lower limit only. The ATLAS-$c$ detection is retained as the quoted peak magnitude in Table~\ref{tab:declines}, with the explicit caveat (Table~\ref{tab:declines}) that it should be treated as an upper limit on the true peak brightness given the absence of a confirmed pre- or post-peak baseline.

\subsection{Colour Evolution}
\label{sec:lcs_colour}

The lower sub-panels of Figure~\ref{fig:lcs} show the BlackGEM colour evolution for
each nova, computed as magnitude differences between contemporaneously observed bands
(within 0.5\,d). The $q-i$ index is available for all six novae; $g-r$, $r-i$, and
$z-i$ are additionally measured for AT\,2024aeql. Multi-band colours are all near zero at peak and evolve only mildly over the 13-day baseline, consistent with an expanding optically thick ejecta shell. All novae show $q-i \lesssim 0.1$\,mag near first detection, rising to $0.4$--$0.6$\,mag over the following days. AT\,2024aifk shows the most gradual
evolution ($q-i = 0.11 \to 0.48$\,mag over 6\,days); AT\,2025dhz the most rapid
($0.40 \to 0.61$\,mag in one day). AT\,2025rza remains near zero throughout its
three-day baseline. AT\,2025guz has a single measurement of $q-i = 0.60 \pm 0.20$\,mag
at day $0.2$. AT\,2025nok rises from $q-i = 0.12 \pm 0.20$\,mag at day $6.2$
to $0.64 \pm 0.18$\,mag at day $7.2$. For AT\,2024aeql, $g-r$ and $r-i$ are near zero at days $2.6$--$3.7$, while $z-i$ is strongly negative: $-0.89 \pm 0.20$\,mag at day $2.6$ and $-1.17 \pm 0.28$\,mag
at day $3.7$, indicating a substantial flux excess in the $z$-band at these epochs.

\section{Spectroscopy}
\label{sec:spec}
Optical spectra were obtained for three of the six novae in this sample:
AT\,2024aeql, AT\,2025dhz, and AT\,2025nok. As described in
Section~\ref{sec:spec_obs}, these are publicly available, already-reduced
classification spectra retrieved from TNS; we apply no further instrumental
reduction, and instead perform our own continuum normalisation, smoothing,
and line-profile analysis directly on the reduced spectra
(shown in Figure~\ref{fig:spec_full}).

\subsection{Spectral Classification}
\label{sec:classification}

We classify each nova using the \citet{Williams1992} scheme based on the
dominant non-Balmer emission features near maximum light.
Fe\,{\sc ii}-type novae show prominent permitted Fe\,{\sc ii} multiplet
emission and have lower ejecta velocities; He/N-type novae are dominated by
high-ionisation He and N lines and have higher velocities.
Classification was performed by measuring the summed equivalent width (EW)
of the Fe\,{\sc ii} diagnostic lines ($\lambda\lambda$\,4924, 5018,
5169\,\AA) against the He/N diagnostic lines (He\,{\sc ii}\,$\lambda$4686,
N\,{\sc iii}\,$\lambda$4640, N\,{\sc ii}\,$\lambda$5679).
He\,{\sc i}\,$\lambda$5876 was excluded from the He/N group as it appears in
both spectral classes.
Only lines detected at $>2\sigma$ above the local continuum rms were
counted.
As a secondary check, the H$\alpha$ FWHM discriminates between the two
classes: Fe\,{\sc ii} novae have FWHM $< 2500$\,km\,s$^{-1}$, while He/N
novae exceed this \citep{Williams1992}.

\begin{figure*}
    \centering
    \includegraphics[width=\textwidth]{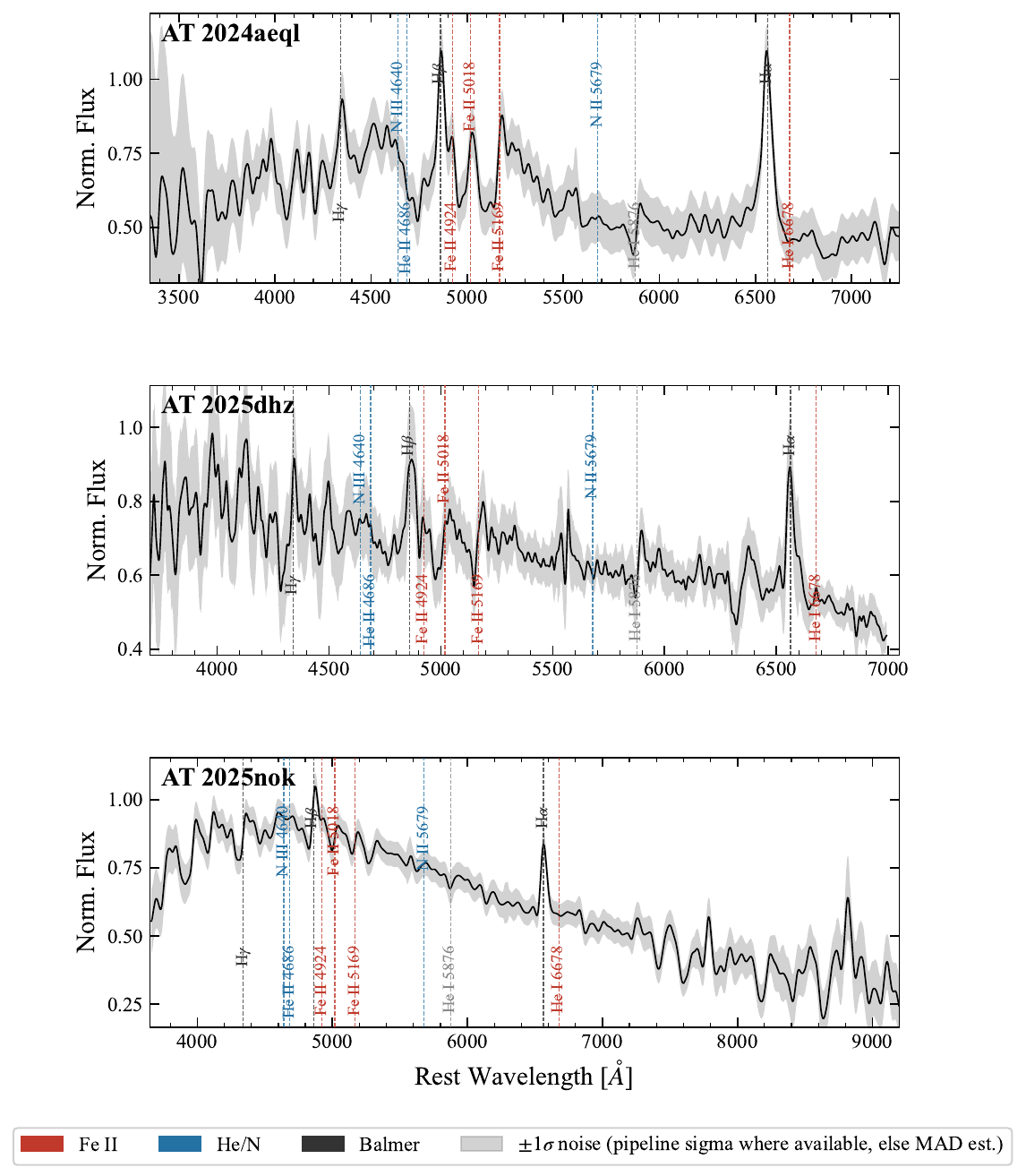}
    \caption{Optical spectra of the three novae.
    Each panel shows the continuum-normalised, smoothed spectrum in the
    rest frame of NGC\,5128 ($z = 0.001825$).
    Dashed vertical lines mark key diagnostic features:
    Fe\,{\sc ii} multiplets ($\lambda\lambda$\,4924, 5018, 5169\,\AA; red),
    He/N diagnostics (He\,{\sc ii}\,$\lambda$4686,
    N\,{\sc iii}\,$\lambda$4640, N\,{\sc ii}\,$\lambda$5679; blue),
    and Balmer lines H$\gamma$, H$\beta$, H$\alpha$ (grey).
    The instrument and epoch post-discovery are noted in each panel. The shaded grey band shows the $\pm1\sigma$ noise level: the pipeline-propagated per-pixel uncertainty for AT\,2024aeql and AT\,2025nok, and a local median absolute deviation (MAD)-based estimate for AT\,2025dhz. Spectra are public TNS classification spectra from \citet{Vassallo2024} and \citet{Pessi2025} (ePESSTO+, NTT/EFOSC2) and \citet{2025TNSCR.905....1C} (SOAR/Goodman).}
    \label{fig:spec_full}
\end{figure*}

The smoothed spectra are shown in Figure~\ref{fig:spec_full} and the
classification scores are given in Table~\ref{tab:spectroscopy}.
All three novae are classified as Fe\,{\sc ii}-type.
AT\,2024aeql has the most secure classification
(Fe\,{\sc ii} score $23.9$\,\AA\ vs.\ He/N score $5.9$\,\AA),
with strong Fe\,{\sc ii} multiplet emission prominent in the
4900--5200\,\AA\ region.
AT\,2025nok is also high-confidence (scores $4.1$ vs.\ $0.4$\,\AA),
with all He/N diagnostic lines below the $2\sigma$ threshold.
AT\,2025dhz has a moderate-confidence classification
(scores $4.5$ vs.\ $2.3$\,\AA) owing to its lower S/N, but its
H$\alpha$ FWHM ($\approx 1398$\,km\,s$^{-1}$) provides definitive
independent confirmation.

\subsection{Emission-Line Measurements}
\label{sec:line_meas}

We follow the methodology of \citet{Aydi2020} and \citet{Shore2012}.
A linear pseudo-continuum was fitted to two line-free sideband regions
for each line (H$\alpha$: $-9000$ to $-5000$ and $+5000$ to
$+9000$\,km\,s$^{-1}$; H$\beta$: $-7500$ to $-5000$ and $+1500$ to
$+2400$\,km\,s$^{-1}$); for AT\,2025dhz, tighter H$\alpha$ sidebands
($\pm3000$--$6000$\,km\,s$^{-1}$) were used to better represent the local
continuum in this lower-S/N spectrum.
The normalised profile was fitted with one to three Gaussian components
in velocity space, with the number of components selected by the Akaike
Information Criterion \citep[AIC;][]{Aydi2020, Aydi2024}: a component was added
only when $\Delta\mathrm{AIC} > 2$.
The H$\beta$ fitting window is restricted to $-8000$ to
$+2500$\,km\,s$^{-1}$ to avoid contamination by
Fe\,{\sc ii}\,$\lambda$4924 at $+3860$\,km\,s$^{-1}$.
The reported FWHM is the half-maximum width of the total combined
model profile above the continuum \citep{Williams1992, Bode2008}.
Equivalent widths (negative for emission) were measured by direct
trapezoidal integration of the observed continuum-normalised spectrum.
All velocities are referenced to $z = 0.001825$ \citep{Harris2010}.
Uncertainties are 1$\sigma$ dispersions from 1000 Monte Carlo realisations
in which noise scaled to the continuum rms was added to the normalised
spectrum.

\begin{figure*}
    \centering
    \includegraphics[width=1\textwidth]{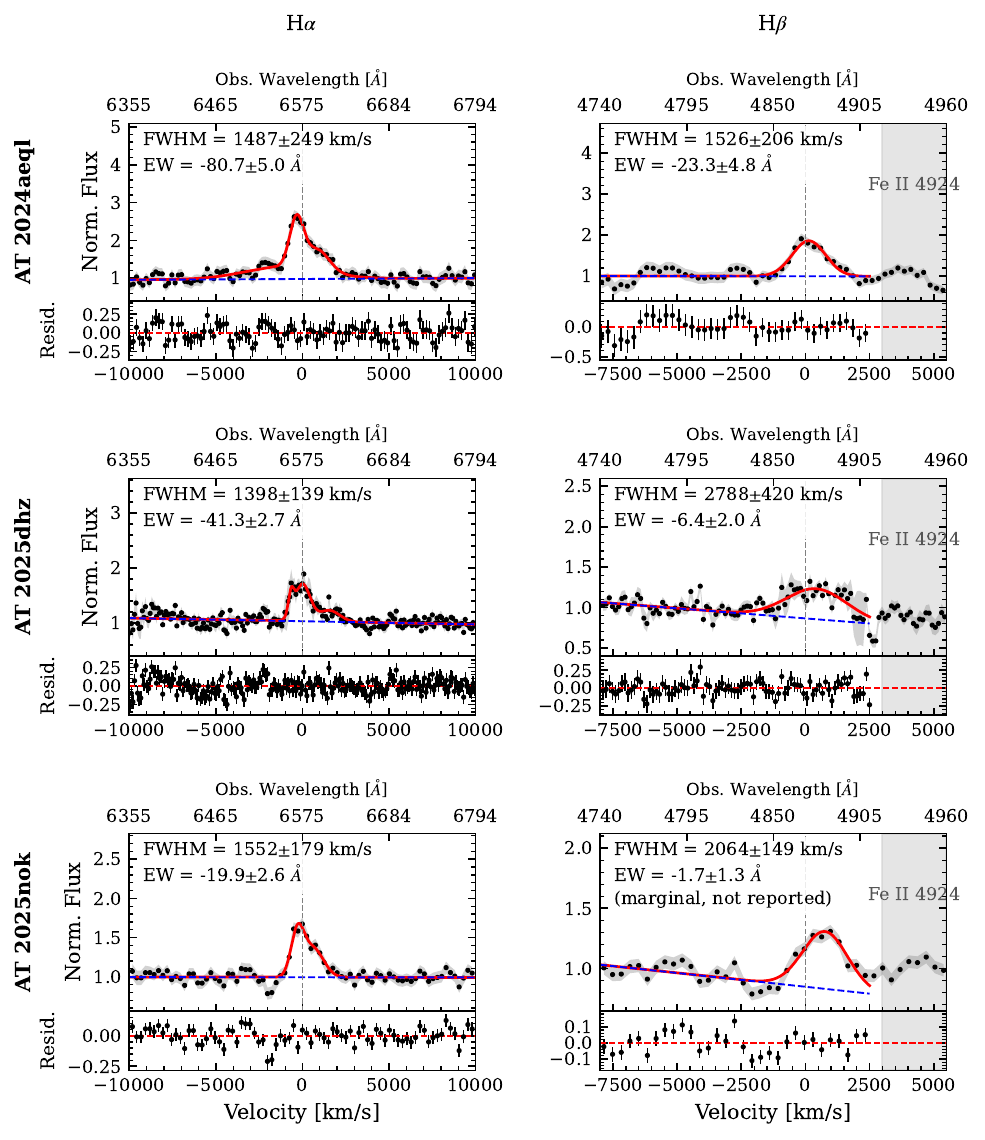}
    \caption{H$\alpha$ (left) and H$\beta$ (right) line profiles for the
    three novae (rows).
    Black points show the continuum-normalised data; the red solid line is
    the best-fitting multi-Gaussian model and the blue dashed line is the
    fitted continuum; residuals are shown below each panel.
    For H$\beta$, the grey shaded region ($v \gtrsim +3000$\,km\,s$^{-1}$)
    marks the onset of Fe\,{\sc ii}\,$\lambda$4924 contamination; the fit
    is restricted blueward of this boundary and the model is extended
    as a dashed line for illustration only.
    The AT\,2025nok H$\beta$ panel is marginal ($1.3\sigma$) and is not
    included in Table~\ref{tab:spectroscopy}.}
    \label{fig:line_profiles}
\end{figure*}

The line profiles and fits are shown in Figure~\ref{fig:line_profiles} and
the measurements are summarised in Table~\ref{tab:spectroscopy}.

\subsubsection{AT\,2024aeql}

The spectrum at $3$\,d shows the richest set of features in the sample
(Figure~\ref{fig:spec_full}, top panel): the Balmer series,
Fe\,{\sc ii} multiplets, N\,{\sc iii}\,$\lambda$4640,
He\,{\sc ii}\,$\lambda$4686, N\,{\sc ii}\,$\lambda$5679, and
He\,{\sc i}\,$\lambda$5876.
The presence of He\,{\sc ii}\,$\lambda$4686 alongside Fe\,{\sc ii} features
is consistent with an Fe iib (hybrid) nova — a spectroscopic sub-type showing
line strengths intermediate between the Fe\,{\sc ii} and He/N classes — classification
at early epochs
\citep[e.g.][]{Williams1992, Strope2010}.
A three-component Gaussian fit to H$\alpha$ gives
FWHM $= 1487 \pm 249$\,km\,s$^{-1}$ and EW $= -80.7 \pm 5.0$\,\AA;
a single Gaussian suffices for H$\beta$
(FWHM $= 1526 \pm 206$\,km\,s$^{-1}$, EW $= -23.3 \pm 4.8$\,\AA),
with both lines giving consistent ejecta velocities.

\subsubsection{AT\,2025dhz}

The SOAR/Goodman spectrum at $1$\,d has the lowest S/N of the three
(Figure~\ref{fig:spec_full}, middle panel), but Fe\,{\sc ii} multiplets,
Balmer lines, and He\,{\sc i}\,$\lambda\lambda$5876, 6678 are clearly
detected.
A three-component fit to H$\alpha$ returns FWHM $= 1398 \pm 139$\,km\,s$^{-1}$
and EW $= -41.3 \pm 2.7$\,\AA.
For H$\beta$, blending with Fe\,{\sc ii}\,$\lambda$4924 inflates the measured
FWHM ($2788 \pm 420$\,km\,s$^{-1}$), which is treated as an upper limit
(Table~\ref{tab:spectroscopy}).

\subsubsection{AT\,2025nok}

The NTT/EFOSC2 spectrum at $2$\,d has the highest S/N and the broadest
wavelength coverage (Figure~\ref{fig:spec_full}, bottom panel).
A two-component fit to H$\alpha$ gives
FWHM $= 1552 \pm 179$\,km\,s$^{-1}$ and EW $= -19.9 \pm 2.6$\,\AA.
The H$\beta$ detection is marginal ($1.3\sigma$) and is not reported.

\subsection{Ejecta Velocities}
\label{sec:velocities}
 The ejecta velocity provides a direct probe of the energetics of the
thermonuclear runaway and, through the relation between ejection
speed and envelope binding energy, an independent constraint on the
underlying white dwarf mass \citep{Livio1992, 2005ApJ...623..398Y}:
faster, more energetic ejecta are generally associated with more
massive white dwarfs and shorter recurrence times.
We estimate the characteristic ejecta velocity as
$v_\mathrm{ej} \approx \mathrm{FWHM_{H\alpha}}/2$,
adopting H$\alpha$ in preference to H$\beta$ owing to the Fe\,{\sc ii}
blending discussed above \citep{Bode2008}.
The three novae give AT\,2025dhz ($v_{\rm ej} \approx 699$\,km\,s$^{-1}$), AT\,2024aeql ($v_{\rm ej} \approx 744$\,km\,s$^{-1}$), and AT\,2025nok ($v_{\rm ej} \approx 776$\,km\,s$^{-1}$). Their H$\alpha$ FWHMs (1398--1552\,km\,s$^{-1}$; Table~\ref{tab:spectroscopy}) are well below the 2500\,km\,s$^{-1}$ FWHM threshold separating Fe\,{\sc ii} from He/N novae \citep{Williams1992}, consistent with the velocity--spectral-class correlation of \citet{DellaValle1995}. These values sit at the
low-velocity end of both Galactic \citep{Aydi2020} and
extragalactic Fe~{\sc ii} samples (\citet{Shafter2011}, for M\,31);
we discuss this offset, and whether it reflects intrinsic population
scatter versus our single-epoch spectroscopic coverage, in
Section~\ref{sec:disc}.

\begin{table*}
    \centering
    \caption{Spectral classification and emission-line measurements for the
    three novae with optical spectra.
    FWHMs are the half-maximum widths of the total multi-Gaussian model
    profiles; EWs are integrated from the continuum-normalised spectrum
    (negative = emission); uncertainties are 1$\sigma$ from 1000 MC
    realisations.
    $\dagger$: H$\beta$ FWHM for AT\,2025dhz is an upper limit owing to
    Fe\,{\sc ii}\,$\lambda$4924 blending.
    AT\,2025nok H$\beta$ is not reported (marginal $1.3\sigma$ detection).}
    \label{tab:spectroscopy}
    \setlength{\tabcolsep}{4pt}
    \begin{tabular}{lccc|cccc}
    \hline
    & \multicolumn{3}{c|}{Classification (\citealt{Williams1992})}
    & \multicolumn{4}{c}{Line measurements} \\
    Nova
      & Fe\,{\sc ii} (\AA) & He/N (\AA) & Class
      & \multicolumn{2}{c}{H$\alpha$} & \multicolumn{2}{c}{H$\beta$} \\
      & & &
      & FWHM (km\,s$^{-1}$) & EW (\AA)
      & FWHM (km\,s$^{-1}$) & EW (\AA) \\
    \hline
    AT\,2024aeql
      & 23.9 & 5.9 & Fe\,{\sc ii}
      & $1487 \pm 249$ & $-80.7 \pm 5.0$
      & $1526 \pm 206$ & $-23.3 \pm 4.8$ \\
    AT\,2025dhz
      & 4.5 & 2.3 & Fe\,{\sc ii}
      & $1398 \pm 139$ & $-41.3 \pm 2.7$
      & $2788 \pm 420^{\dagger}$ & $-6.4 \pm 2.0^{\dagger}$ \\
    AT\,2025nok
      & 4.1 & 0.4 & Fe\,{\sc ii}
      & $1552 \pm 179$ & $-19.9 \pm 2.6$
      & \multicolumn{2}{c}{—} \\
    \hline
    \end{tabular}
\end{table*}

\section{Nova Rate and Spatial Distribution}
\label{sec:rate}
In this section we derive the observed nova rate directly from the
cadence and depth of the BlackGEM survey. Section~\ref{sec:spatial_mc}
then corrects this for the galaxy's incomplete spatial coverage and
dust-lane obscuration to arrive at an estimate of the intrinsic
(global) nova rate. We estimate the cadence- and depth-corrected
observed nova rate using a Monte Carlo template method.
\label{sec:spatial}
\subsection{Spatial Distribution}
\begin{figure}
    \centering
    \includegraphics[width=1.115\columnwidth]{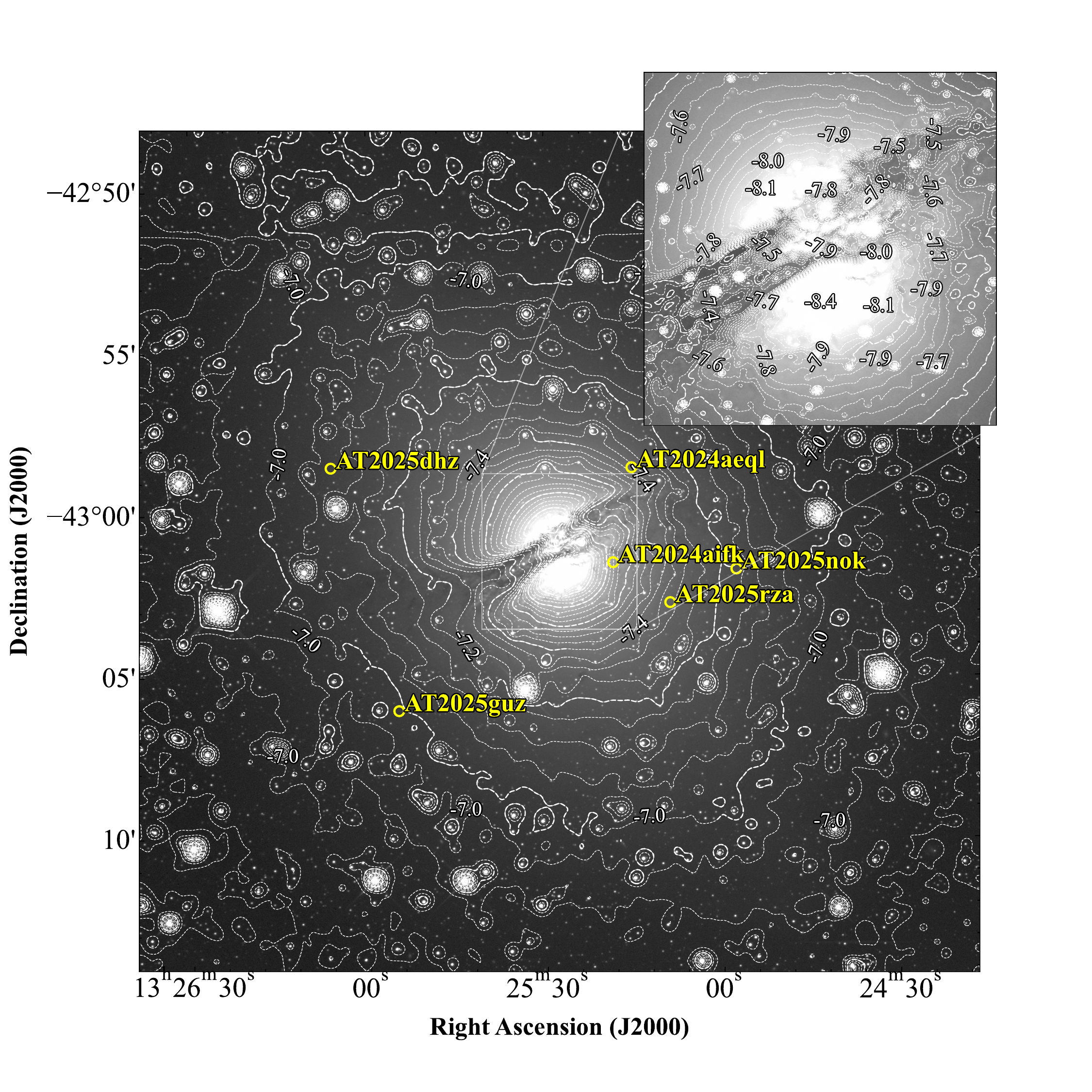}
    \caption{Positions of the six novae (red circles) overlaid on a
    BlackGEM $q$-band image of NGC\,5128.
    White contours show the position-dependent $5\sigma$ limiting
    magnitude of a representative BlackGEM epoch, converted to absolute
    magnitude units at $d = 3.8$\,Mpc \citep{Harris2010}, ranging from
    $M_\mathrm{lim} \approx -7.0$ in the outer field to $\approx -8.2$
    on the galaxy core.
    The inset shows a zoom of the central $3' \times 3'$ region around
    the dust lane. North is up, east is left.}
    \label{fig:spatial}
\end{figure}

The positions of all six novae are shown in Figure~\ref{fig:spatial},
overlaid on a BlackGEM $q$-band image of NGC\,5128.
The white contours show the position-dependent $5\sigma$ limiting
magnitude of a representative BlackGEM epoch, converted to minimal absolute
magnitude limit required for a detection at the distance of NGC\,5128, ranging from
$M_\mathrm{lim} \approx -7.0$ in the outer field to $\approx -8.2$
in regions on the bright galaxy core.
The limiting depth degrades toward the nucleus because of the elevated background from the galaxy's integrated stellar light.

Three of the six novae lie within a projected radius of $\approx5$\,kpc
of the nucleus, with the remaining three (AT\,2025nok, AT\,2025guz, and
AT\,2025dhz) at $6$--$8$\,kpc. AT\,2025dhz, at $\approx8.3$\,kpc, lies at
the largest projected radius in the sample.
None of the six novae is projected within the prominent dust lane;
optical surveys are effectively blind to novae behind this structure,
and this incompleteness is accounted for in the spatial simulation
described in Section~\ref{sec:spatial_mc}.

\subsection{Observed Nova Rate}
\label{sec:obs_rate}

We estimate the cadence- and depth-corrected observed nova rate using a
Monte Carlo template method.
The survey schedule was reconstructed from the BlackGEM forced-photometry
light-curve files for all six novae, yielding 505 unique $q$-band epochs
spanning MJD\,60099--60882 ($T_\mathrm{span} = 783$\,d, 2.144\,yr),
obtained with three telescope units (BlackGEM-2, -3, and -4).
Both the \texttt{QC-FLAG} and \texttt{TQC-FLAG} quality columns were
used to reject epochs flagged as unreliable (\texttt{red}).
For each epoch the median $5\sigma$ limiting magnitude
(\texttt{LIMMAG\_ZOGY}) across all files provides the survey depth.

We model only the BlackGEM selection function because all six novae are BlackGEM detections (Section~\ref{sec:discovery}): the rate we infer is the one required to produce the novae that BlackGEM detected. Including GOTO and ATLAS detections would require modelling those surveys' cadence, depth and footprint as well; adding their detections without doing so would bias the rate high. As the detection template we use the light curve of AT\,2025dhz, which
has the densest $q$-band sampling of any nova in the sample
(22 detections spanning $-1.1$ to $5.1$\,d relative to peak;
Section~\ref{sec:lcs_dhz}), and is the only one in which BlackGEM samples both the rise and the decline densely. Its decline time ($t_2 = 7.9$\,d) is also close to the median of the four measured values (8.3\,d), so it is representative of the novae BlackGEM detects.
No extinction correction is applied ($A_q = 0$) because we seek the
observed rate, uncorrected for Galactic absorption.

The Monte Carlo routine draws $N_\mathrm{trials} = 500{,}000$ random outburst
epochs uniformly over the survey baseline.
For each trial, the template light curve is shifted to that epoch and
compared against the per-epoch limiting magnitudes.
A nova is counted as detected if its modelled apparent magnitude falls
below the limiting magnitude in at least two independent observations,
consistent with the two-detection discovery criterion applied
throughout this work.
The resulting detection efficiency is $\varepsilon = 0.354$, giving
an effective survey time
$T_\mathrm{eff} = \varepsilon \times T_\mathrm{span} = 0.759$\,yr.
The observed (cadence- and depth-corrected) nova rate is then:
\begin{equation}
    R_\mathrm{obs} = \frac{N_\mathrm{nova}}{T_\mathrm{eff}}
    = \frac{6}{0.759\,\mathrm{yr}} = 7.9^{+4.7}_{-3.1}\,\mathrm{yr}^{-1},
    \label{eq:robs}
\end{equation}
where the uncertainties are the $1\sigma$ Poisson confidence limits for $N=6$ (3.62--9.58 events; \citealt{Gehrels1986}).
To test how much $R_{\rm obs}$ depends on the choice of template, we repeated the calculation with each of the other novae that have enough post-peak $q$-band detections as the template. AT\,2024aeql, AT\,2024aifk and AT\,2025nok give $\varepsilon = 0.478$, 0.484 and 0.313, and hence $R_{\rm obs} = 5.9$, 5.8 and 8.9\,yr$^{-1}$, compared with 7.9\,yr$^{-1}$ for AT\,2025dhz. (AT\,2025guz and AT\,2025rza cannot be used: the former has three $q$-band detections within 0.2\,d, the latter none after its brightest point.) The two lower values come from the templates observed for longest after peak, which remain detectable for longer in the simulation. We adopt the AT\,2025dhz value and treat the range across templates, $-27$ to $+13$ per cent, as a systematic uncertainty (Section~\ref{sec:disc_limits}).
This rate is corrected for temporal coverage and limiting-magnitude
depth within the BlackGEM survey footprint, but is not yet corrected
for the fraction of the galaxy unobserved due to spatial coverage or
dust-lane obscuration; that correction is derived in
Section~\ref{sec:spatial_mc}.

\subsection{Detection Efficiency via Spatial Monte Carlo Simulation}
\label{sec:spatial_mc}

To correct $R_\mathrm{obs}$ for the incomplete spatial coverage of
BlackGEM across NGC\,5128, we employ a separate Monte Carlo simulation
that distributes synthetic novae across the entire galaxy and asks what
fraction BlackGEM would detect given its actual cadence, depth, and
footprint.

\subsubsection{Simulation design}

The simulation operates on the BlackGEM observation log retrieved from
the BlackGEM database, comprising the same 505 epochs used in
Section~\ref{sec:obs_rate}.
For each assumed annual intrinsic rate $R$, one thousand Monte Carlo
trials are performed.
In each trial:
\begin{enumerate}
    \item A number of novae $N \sim \mathrm{Poisson}(R \times T_\mathrm{span})$
          is drawn, where $T_\mathrm{span} = 2.144$\,yr is the same survey baseline
          used in Section~\ref{sec:obs_rate}.
    \item Peak epochs are drawn uniformly over the survey baseline.
    \item Sky positions are drawn from a two-dimensional Gaussian centred on NGC\,5128, with semi-major axis $\sigma_a =$ 266\,arcsec and semi-minor axis $\sigma_b =$ 208\,arcsec at position angle PA\,$=$ $40\degr$ (east of north), obtained by fitting a two-dimensional Gaussian to the stellar light in the BlackGEM $q$-band reference image, with foreground stars and the dust lane masked. Its orientation agrees with the classical photometric major-axis PA of $35\degr$ reported for the inner isophotes in earlier photographic-plate studies \citep[e.g.][]{1979AJ.....84..284D}. Novae whose positions fall within the dust-lane mask (a $1.9\arcmin \times 8.5\arcmin$ box along the lane, PA\,$=120\degr$) are excluded, as they would not be recoverable by optical imaging.
In spiral galaxies novae follow the light of the bulge and disk with different weights \citep{1987ApJ...318..520C, Shafter2001, Darnley2006}, whereas in giant ellipticals they follow the light \citep{Shara2016}, which for a single old population also traces the stellar mass and $K$-band luminosity. Away from the dust lane, NGC\,5128 is in the latter regime. Figure~\ref{fig:light} compares the adopted Gaussian with the $q$-band light. Its $1\sigma$, $2\sigma$ and $3\sigma$ contours enclose 39, 86 and 99 per cent of the synthetic novae and 44, 77 and 94 per cent of the galaxy's light: the light is slightly more concentrated towards the centre and has a more extended halo than the Gaussian, as expected for an early-type profile. Five of the six novae lie within the $2\sigma$ contour and AT\,2025guz lies on it, and their distribution in elliptical radius is consistent with both the Gaussian and the light (Kolmogorov--Smirnov $p = 0.99$ and 0.84). With six novae a more detailed model is not warranted; instead we test the sensitivity to the assumed profile in Section~\ref{sec:intrinsic_rate}.

\begin{figure*}
  \centering
  \includegraphics[width=1\textwidth]{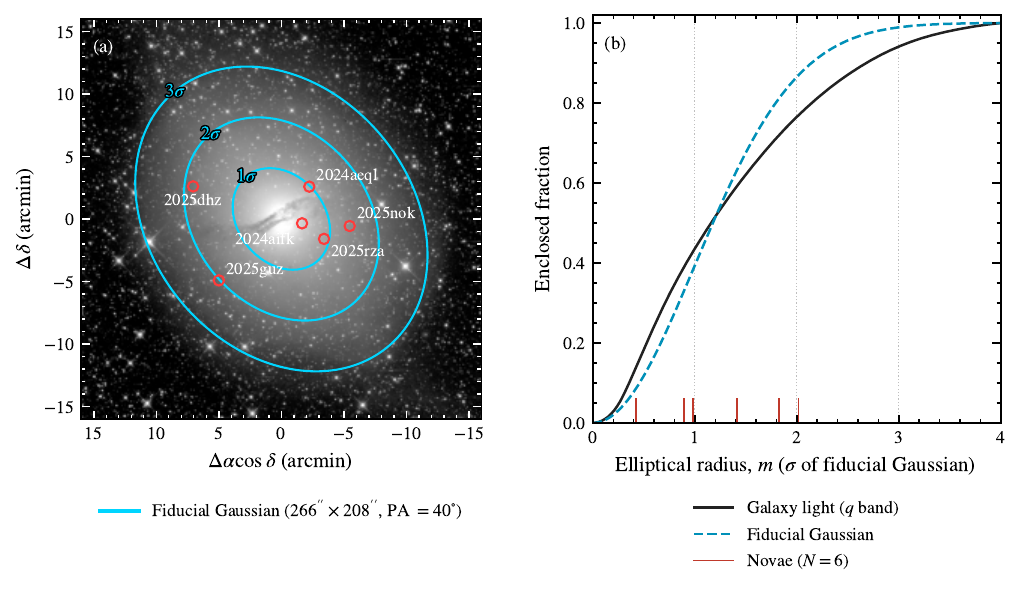}
  \caption{(a) BlackGEM $q$-band image of NGC\,5128 with the $1\sigma$, $2\sigma$ and $3\sigma$ contours of the Gaussian spatial model used in the simulation ($\sigma_a \times \sigma_b = 266\arcsec \times 208\arcsec$, PA\,$=40\degr$), fitted to the galaxy light. Red circles mark the six novae. (b) Cumulative fraction of the $q$-band light (solid; foreground stars and the dust lane masked and interpolated) and of the Gaussian model (dashed) as a function of elliptical radius in units of the model $\sigma$. Ticks mark the six novae.}
  \label{fig:light}
\end{figure*}

    \item Peak absolute magnitudes and decline times $t_2$ are coupled through the MMRD relation of \citet{DellaValle1995}, with $t_2$ drawn from a log-normal prior (median 10\,d, $\sigma_{\log} = 0.6$, clipped to 1--200\,d); each $t_2$ maps to a single $M_{\rm peak}$, and the effect of this choice is discussed in Section~\ref{sec:disc_limits}. Each synthetic light curve rises to $M_{\rm peak}$ as $M(t) = M_{\rm peak} + 2.5\,[(t-t_{\rm peak})/1.5\,{\rm d}]^2$ and then declines linearly in magnitude at $2/t_2$\,mag\,d$^{-1}$; it is converted to an apparent BG-$q$ magnitude with $(m-M)_0 = 27.89$.
    \item Each nova is checked against every BlackGEM epoch using a
          per-image, position-dependent limiting magnitude; a nova is
          detected if it exceeds the local depth in $\geq 2$ epochs.
\end{enumerate}

For each assumed rate $R$, the mean number of novae detected per year
is recorded, yielding the detection-rate curve shown in
Figure~\ref{fig:rate_curve}.

\subsubsection{Intrinsic nova rate}
\label{sec:intrinsic_rate}

\begin{figure}
    \centering
    \includegraphics[width=\columnwidth]{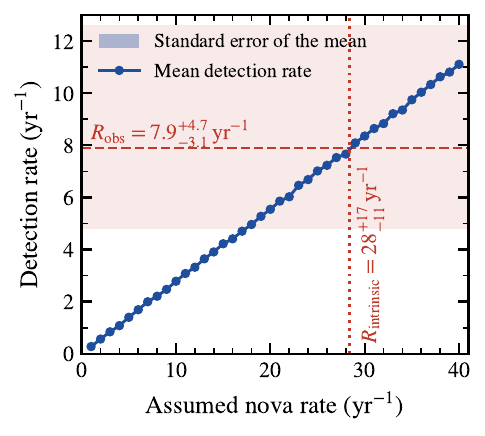}
    \caption{Mean BlackGEM $q$-band detection rate as a function of assumed
intrinsic nova rate in NGC~5128 (blue circles and line), from 1000 Monte
Carlo realisations per rate point; the pale blue envelope shows the standard error of the mean detection rate at each assumed rate, which is negligible with 1000 realisations. The horizontal dashed line and shaded band mark the observed rate $R_{\rm obs} =$ $7.9^{+4.7}_{-3.1}$\,yr$^{-1}$ ($1\sigma$ Poisson limits), the vertical dotted line marks the corresponding inferred intrinsic rate, $R_{\rm intrinsic} \approx$ $28^{+17}_{-11}$\,yr$^{-1}$, obtained by reading the curve at the limits of the band. The adopted spatial model is the Gaussian fitted to the galaxy light (Fig.~\ref{fig:light}).}
    \label{fig:rate_curve}
\end{figure}

Figure~\ref{fig:rate_curve} shows that the simulated detection rate
scales linear with the assumed intrinsic rate, reflecting a
roughly constant combined efficiency (cadence $\times$ depth $\times$
spatial coverage $\times$ dust-lane loss) across the simulated range. This yields:

\begin{equation}
  R_{\rm intrinsic} \approx 28^{+17}_{-11}\,{\rm yr^{-1}}
  \label{eq:rintrinsic}
\end{equation}
where the uncertainties combine the $1\sigma$ Poisson limits on $R_{\rm obs}$ (4.8 and 12.6\,yr$^{-1}$; Section~\ref{sec:rate}) with the statistical uncertainty of the simulation. Because each simulated nova is detected or missed independently of the others, the expected detection rate is proportional to the intrinsic rate, so the simulated curve (Figure~\ref{fig:rate_curve}) is a straight line through the origin with slope 0.278. Dividing the limits on $R_{\rm obs}$ by this slope gives $^{+17.0}_{-11.2}$\,yr$^{-1}$. The uncertainty of the simulated curve, the standard error of the mean of the 1000 realisations at each rate (shaded in Figure~\ref{fig:rate_curve}), is 0.06\,yr$^{-1}$ at the observed rate (0.8 per cent), i.e. 0.2\,yr$^{-1}$ on $R_{\rm intrinsic}$; added in quadrature, it does not change the result. The uncertainty on $R_{\rm intrinsic}$ is therefore set by the number of novae detected, not by the simulation. The factor of $\approx 3.6$ ($=1/0.278$) between $R_\mathrm{obs}$ and
$R_\mathrm{intrinsic}$ reflects the combined effect of survey gaps,
limiting-magnitude losses, dust-lane obscuration, and incomplete
spatial coverage of the galaxy's outer regions.
We note that this result depends on the assumed spatial distribution
of novae (Section~\ref{sec:spatial}) and the luminosity prior; these
systematic uncertainties are discussed in Section~\ref{sec:disc_limits}. We repeated the simulation for Gaussians more compact and more extended than the adopted one ($180\arcsec\times180\arcsec$ to $420\arcsec\times400\arcsec$, including the $288\arcsec\times252\arcsec$ model) and find $R_{\rm intrinsic} = 25.9$--$31.2$\,yr$^{-1}$, i.e. $-9$ to $+10$ per cent of the adopted value, so the result is robust against the choice of width. This is smaller than the statistical uncertainty.

\subsection{Luminosity-Specific Nova Rate}
\label{sec:nuK}

To place the nova rate of NGC\,5128 in the context of other galaxies
we compute the luminosity-specific nova rate $\nu_K$, defined as the
number of novae per year per $10^{10}\,L_{K,\odot}$ of host $K$-band
luminosity \citep{DellaValle1994, Williams2004}:
\begin{equation}
    \nu_K = \frac{R_\mathrm{intrinsic}}{L_K / 10^{10}\,L_{K,\odot}}.
    \label{eq:nuK}
\end{equation}
We adopt the total $K_s$-band magnitude from the 2MASS Large Galaxy
Atlas ($K_T = 4.38$; \citealt{Jarrett2003}), and the solar absolute
$K$-band magnitude $M_{K,\odot} = 3.27$ \citep{Willmer2018},
following the approach of \citet{Shafter2011}.
Our updated distance gives
$M_K = -23.51$, and hence:
\begin{equation}
    L_K = 10^{(M_{K,\odot}-M_K)/2.5} = 5.15 \times 10^{10}\,L_{K,\odot}.
    \label{eq:LK}
\end{equation}
Substituting into Equation~(\ref{eq:nuK}):
\begin{equation}
  \nu_K = \frac{28.4}{5.15}
        = 5.5^{+3.3}_{-2.2}\
          \mathrm{yr^{-1}\ per\ 10^{10}}\,L_{K,\odot}
  \label{eq:nuK_result}
\end{equation}
where the uncertainty combines the Poisson error on $R_\mathrm{intrinsic}$
and the contribution from the distance modulus uncertainty in quadrature.

\begin{figure*}
    \centering
    \includegraphics[width=\textwidth]{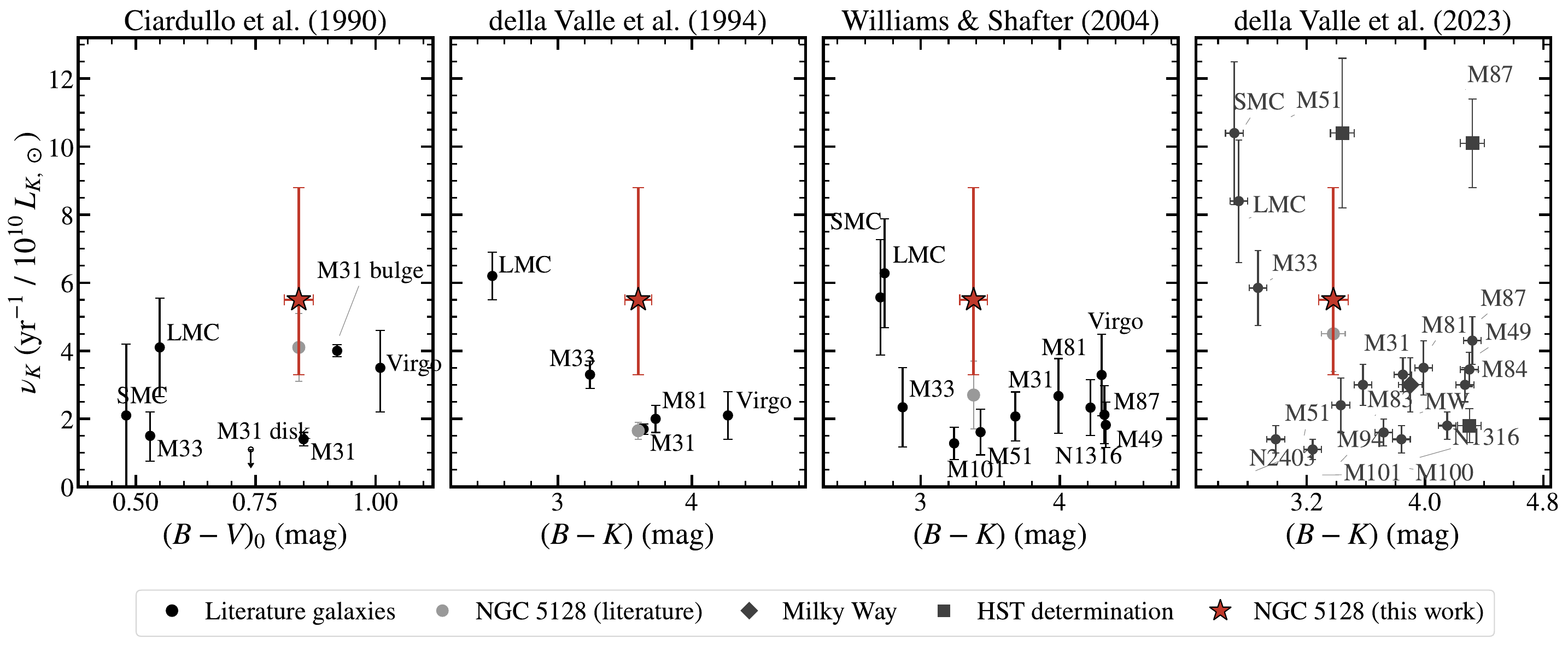}
    \caption{Luminosity-specific nova rate $\nu_K$ as a function of
    integrated galaxy colour across four reference compilations.
    \textit{Panel 1}: \citet{Ciardullo1990}, $(B-V)_0$ colour axis.
    \textit{Panels 2--4}: \citet{DellaValle1994}, \citet{Williams2004},
    and \citet{DellaValle2023}, $(B-K)$ colour axis.
    Grey points mark the NGC\,5128 value from each literature compilation; the red star shows the result of this work ($\nu_K =$ $5.5^{+3.3}_{-2.2}$\,yr$^{-1}$ per $10^{10}\,L_{K,\odot}$), plotted at the $(B-K)$ colour adopted for NGC\,5128 in each compilation. All four literature values for NGC\,5128 use the nova rate of \citet{Ciardullo1990}, $28 \pm 7$\,yr$^{-1}$; they differ only in the adopted $K$-band luminosity.}
    \label{fig:nuK_comparison}
\end{figure*}

The integrated $(B-K)$ colour used to locate NGC\,5128 on the
comparison diagrams of Figure~\ref{fig:nuK_comparison} is
$(B-K) = B_T - K_T = 7.84 - 4.38 = 3.46$\,mag (apparent, RC3 and
2MASS respectively), consistent with the values adopted for NGC\,5128
in previous nova rate compilations
(3.38--3.60; \citealt{Williams2004, DellaValle2023}).

We note that the $K$-band luminosities compiled in the literature are
not all derived in a uniform photometric system.
\citet{Williams2004} explicitly show that the choice between the
$B$--$K$ colour method and the 2MASS isophotal magnitude leads to
differences of up to a factor of $\sim 1.6$ in $\nu_K$ for an
individual galaxy.
Our adopted method uses the total extrapolated 2MASS magnitude (which
is identical in approach to that used by \citealt{Shafter2011} for
M\,31), so comparisons with galaxies for which only isophotal
magnitudes are available carry a systematic uncertainty of this order.

Figure~\ref{fig:nuK_comparison} places our result in the context of
previous determinations spanning four decades.
Table~\ref{tab:nuK} summarises the values shown.

Our value of $\nu_K =$ $5.5^{+3.3}_{-2.2}$\,yr$^{-1}$ per $10^{10}\,L_{K,\odot}$
is a factor of $\approx 1.3$ higher than the originally published
\citet{Ciardullo1990} result for NGC\,5128 ($\nu_K = 4.2$\,yr$^{-1}$),
consistent within $1\sigma$ given the combined uncertainties.
Both studies adopt the same distance ($(m-M)_0 = 27.90$\,mag in
\citealt{Ciardullo1990}; 27.89\,mag here, \citealt{Harris2010}), and their
total rate for the elliptical component, $28 \pm 7$\,yr$^{-1}$, is the same
as ours. The difference in $\nu_K$ therefore comes entirely from the adopted
$K$-band luminosity: their value implies $L_K \approx 6.7 \times 10^{10}\,L_{K,\odot}$,
compared with the 2MASS value of $5.15 \times 10^{10}\,L_{K,\odot}$ used here.
It is similarly consistent at the $1\sigma$ level with the rate measured
in M\,31 ($\nu_K = 3.3 \pm 0.4$; \citealt{Shafter2011}) and within
 $0.7\sigma$ of M\,87 from HST ($\nu_K = 7.9 \pm 1.2$;
\citealt{Shara2016}). Using any of the alternative detection templates of
Section~\ref{sec:rate} would give $\nu_K \approx 4.0$--6.2 (Section~\ref{sec:disc_limits}),
which does not change these comparisons.
The broader implications of this result are discussed in
Section~\ref{sec:disc_nuK}.

\begin{table}
\centering
\caption{Luminosity-specific nova rates for NGC\,5128 and selected
comparison galaxies. Uncertainties on literature values are as quoted
in the original papers; dashes indicate no formal uncertainty given.}
\label{tab:nuK}
\setlength{\tabcolsep}{6pt}
\begin{tabular}{llcc}
\hline
Galaxy & Reference & $\nu_K$ & $B-K$ \\
          & & (yr$^{-1}$\,/\,$10^{10}\,L_{\odot,K}$) & (mag) \\
\hline
NGC\,5128 & \citet{Ciardullo1990} & 4.2 & 3.46 \\
M\,31 & \citet{Shafter2011} & $3.3 \pm 0.4$ & $3.70^a$ \\
M\,87 & \citet{Shara2016}$^\dagger$ & $7.9 \pm 1.2$ & 4.32 \\
NGC\,5128 & This work & $5.5^{+3.3}_{-2.2}$ & 3.46 \\
\hline
\end{tabular}
\begin{minipage}{\columnwidth}
\vspace{1mm}
\footnotesize
$^a$ M\,31 $B-K = 3.70$ from \citet{Williams2004}.\\
$^\dagger$ HST NUV survey; see \citet{Shara2016}.
\end{minipage}
\end{table}


\subsection{Globular Cluster Association}
\label{sec:gc}

The globular cluster system of NGC\,5128 is one of the most extensively
studied of any galaxy within 5\,Mpc, comprising several thousand
spectroscopically confirmed members \citep{Harris2010, Woodley2010}.
Dense stellar environments such as GCs enhance the formation efficiency
of close binary systems through dynamical interactions
\citep{Knigge2011}, and GC-hosted novae have been proposed as a
potentially distinct sub-population with higher WD masses and faster
decline rates compared to field novae.

We cross-matched the positions of all six novae against the
\citet{Harris2004} and \citet{Woodley2010} GC catalogues, which
together provide $\gtrsim 1700$ spectroscopically confirmed members
with sub-arcsecond astrometry across the body of NGC\,5128.
No positional coincidence is found within the astrometric uncertainties
of the TNS coordinates ($\lesssim 1$\,arcsec) for any of the six novae.
We therefore classify all six as field novae with no evidence of
GC association at the spatial resolution of the present data.

The non-detection of GC-associated novae does not imply their absence.
The GC system subtends only a small fraction of the total projected
stellar mass of NGC\,5128, and our sample of six novae is too small
for a statistically meaningful comparison of GC-hosted versus field
nova rates.
Future, larger samples from continued BlackGEM monitoring of NGC\,5128
will be better placed to address this question.

\section{Discussion}
\label{sec:disc}
\subsection{Photometric Properties and MMRD Comparison}
\label{sec:disc_mmrd}

The four novae with measured decline times span $t_2 = 7.3$--$19.5$\,d,
placing three in the fast speed class and one (AT\,2024aifk) in the
moderately fast class. These values are broadly representative of extragalactic nova populations
at a comparable phase coverage: the peak-normalised $t_2$ distribution
in M\,31 ranges from $\lesssim 2$\,d to $\gtrsim 100$\,d, with a median
near $\sim 15$\,d \citep{Shafter2011, Darnley2006}.
Our sample is inevitably biased toward faster, more luminous novae, given
the photometric depth and cadence of the survey
($M_\mathrm{lim} \approx -7.0$ to $-8.2$ in the outer regions and
toward the galaxy core, respectively), which suppresses the detection
of intrinsically faint, slow novae.
The two novae without a measurable $t_2$ (AT\,2025guz and AT\,2025rza)
have only strict lower limits ($t_2 > 2$\,d and $t_2 > 1$\,d,
respectively), reflecting their short observed post-peak baselines
rather than a confirmed decline rate. These lower limits alone are
consistent with either the fast or moderately fast speed class, and we
do not draw a conclusion about their true decline speed from this
sample.

The MMRD relation of \citet{DellaValle1995} predicts that novae with
$t_2 \sim 2$\,d reach absolute magnitudes near $M_V \approx -9.5$,
while $t_2 \sim 20$\,d novae peak at $M_V \approx -8.0$.
Our measured $M_\mathrm{peak}$ values of $-10.03$ to $-8.57$ (Table~\ref{tab:declines})
are in reasonable agreement with these expectations, given the
cross-band comparisons involved (our measurements are in the $i$, $q$,
or $o$ bands, not $V$) and the known scatter in the MMRD ($\sim 0.5$\,mag).
The sample size precludes a robust fit of an independent MMRD for
NGC\,5128; however, the consistency with the established relation
supports the distance modulus adopted throughout this work and provides independent
evidence that these are genuine classical novae at the distance of NGC\,5128 rather than foreground interlopers. We note that this consistency check uses the independently measured peak
magnitudes and decline times from Table \ref{tab:declines}, and not values conditioned on the
MMRD prior adopted in the Monte Carlo incompleteness correction of
Section~\ref{sec:rate}. Because our bands include H$\alpha$ (Section~\ref{sec:lcs_declines}), the continuum decline times are probably somewhat shorter than those quoted, which would move these novae slightly towards the fast, luminous end of the MMRD.

All six light curves are morphologically smooth (class S in the
scheme of \citealt{Strope2010}), with no evidence of plateaus, cusps,
oscillations, or secondary maxima.
The broken-linear fits reveal a consistent pattern: an initial steep
decline ($f_1 = 0.29$--$0.72$\,mag\,d$^{-1}$) that shallows
dramatically after $t_\mathrm{break} \approx 2.1$--$2.4$\,d ($f_2 = 0.04$--$0.27$\,mag\,d$^{-1}$), a morphology consistent with the optically thick fireball phase transitioning to the nebular plateau
seen in many fast Fe\,{\sc ii} novae \citep{Strope2010}.
The colour evolution (Section~\ref{sec:lcs_colour}) follows the
expected pattern: $q-i \approx 0$ near peak, rising to $0.3$--$0.5$\,mag
as the fireball cools and spectral features redden the broadband colours.

\subsection{Spectroscopic Classification and Ejecta Velocities}
\label{sec:disc_spec}

All three spectroscopically observed novae are classified as Fe\,{\sc ii}-type, with H$\alpha$ ejecta velocities ($v_{\rm ej} \approx {\rm FWHM}/2$) in the range 700--780\,km\,s$^{-1}$. The Fe\,{\sc ii} classification, combined with the fast decline rates and smooth light-curve morphologies, is internally consistent: Fe\,{\sc ii} novae are typically slower and less luminous than He/N novae, associated with less massive WDs accreting at lower rates in longer-period systems \citep{Williams1992, Chomiuk2021}. Our three measured velocities place these novae towards the low-velocity end of the Fe\,{\sc ii} distribution: \citet{Aydi2020} find a median H$\alpha$ FWHM of $\sim 2000$\,km\,s$^{-1}$ for a sample of Galactic Fe\,{\sc ii} novae, above our values of 1400--1550\,km\,s$^{-1}$ (Table~\ref{tab:spectroscopy}). This offset is not due to low luminosity: AT\,2025dhz, AT\,2024aeql, and AT\,2025nok have $M_{\rm peak}$ between $-9.04$ and $-10.03$ (Table~\ref{tab:declines}), placing them toward the brighter end of the classical nova luminosity function rather than the fainter end. Instead, we interpret the lower velocities as reflecting the established scatter in the velocity--luminosity relation among Fe\,{\sc ii} novae \citep{DellaValle1995}, rather than a luminosity-driven effect. We note that, as discussed in Section~\ref{sec:intro} and Section~\ref{sec:obs}, all three
spectra were obtained at a single early epoch ($+1$ to $+3$\,d post-discovery); since Balmer line widths are known to evolve as the pseudo-photosphere recedes, epoch-matching cannot be excluded as an additional contributor to the offset from the \citet{Aydi2020} Galactic median, alongside the established intrinsic scatter in the velocity--luminosity relation.

AT\,2024aifk, AT\,2025guz and AT\,2025rza have no spectra, so their identification as classical novae rests on photometric and environmental grounds.
(i)~Their peak absolute magnitudes ($-9.5$, $-8.6$ and $-10.0$; Table~\ref{tab:declines}) are typical of classical novae, and far fainter than supernovae and below most SN impostors and LBV giant eruptions ($M \lesssim -11$; e.g.\ \citealt{2019NatAs...3..676P}).
(ii)~AT\,2024aifk, the only one with a measured decline, fades smoothly by 2\,mag in $\approx 20$\,d with no plateau or rebrightening. Luminous red novae show plateaus lasting weeks to months and much redder colours, and LBV eruptions last months to years. For AT\,2025guz and AT\,2025rza the baselines are too short to test this.
(iii)~All three lie 1.9--7.7\,kpc from the nucleus, outside the dust lane, in the old stellar population of a giant elliptical where massive-star eruptions are not expected, and their radial distribution is consistent with that of the confirmed novae (Section~\ref{sec:spatial}).

\subsection{The Luminosity-Specific Nova Rate in Context}
\label{sec:disc_nuK}

Our derived $\nu_K =$ $5.5^{+3.3}_{-2.2}$\,yr$^{-1}$ per $10^{10}\,L_{K,\odot}$ (Section~\ref{sec:nuK}) is the first
determination for NGC\,5128 based on spectroscopically classified
novae and a quantified detection efficiency.
Placed on the \citet{DellaValle2023} compilation (Figure~\ref{fig:nuK_comparison},
panel 4), NGC\,5128 with $(B-K) = 3.46$ falls in the middle of the
red-galaxy sequence, consistent with the trend of increasing $\nu_K$
with redder galaxy colour that is now well established \citep{DellaValle1994, Williams2004, DellaValle2023}.

Notably, our value is consistent with M\,31 ($\nu_K = 3.3 \pm 0.4$;
\citealt{Shafter2011}) at the $1\sigma$ level, despite the very
different morphological types and stellar populations of the two
galaxies (NGC\,5128 is a giant elliptical; M\,31 a grand-design
spiral).
The $(B-K)$ colours of the two systems differ substantially -- 3.46
versus 3.70 -- placing them at different positions on the colour--$\nu_K$
diagram, yet their rates overlap.
This apparent tension may reflect the combined statistical uncertainties
(both samples carry $\gtrsim 30$--$40$ per cent errors) rather than
an intrinsic similarity, and underlines the need for larger nova samples
in both galaxies before conclusions about the Hubble-type dependence of
$\nu_K$ can be drawn at the level of precision required to test binary
population synthesis predictions.

M\,87 ($\nu_K = 7.9 \pm 1.2$; \citealt{Shara2016}, $(B-K) = 4.32$) lies $0.7\sigma$ above our NGC\,5128 value.
M\,87 is a substantially more massive elliptical with a redder colour
and a dominant old stellar population, and its high $\nu_K$ is consistent
with model predictions that the nova rate scales with the fraction of
close binary WD systems formed from an old, metal-rich population
\citep{Yungelson1997}. We do not consider this offset
statistically significant.

The two surveys of NGC\,5128 have complementary strengths. \citet{Ciardullo1990} detected twice as many novae (12 in their complete sample) in seven epochs of H$\alpha$ CCD imaging over five years, without spectroscopic confirmation, and estimated their completeness from the mean H$\alpha$ lifetime of novae in the bulge of M\,31; because their images and per-epoch detection limits are not available, their efficiency cannot be forward-modelled in the way ours is. Our sample is half as large, but three of its six members are spectroscopically classified, and the detection efficiency is forward-modelled using the cadence and position-dependent depth of each epoch. Their H$\alpha$ survey follows the slowly fading line emission, so each nova stays detectable for longer, and its selection function differs strongly from that of a broadband survey. The two determinations are therefore largely independent. Both adopt the same distance ($(m-M)_0 = 27.90$ and 27.89\,mag), and their total rate for the elliptical component, $28 \pm 7$\,yr$^{-1}$, is identical to our $R_{\rm intrinsic}$. Because the selection functions differ, the nova counts cannot be pooled. Treating the two $\nu_K$ values as independent estimates, with the 25 per cent uncertainty of their rate applied to their $\nu_K$ ($4.2 \pm 1.0$), an inverse-variance-weighted combination gives $\nu_K \approx 4.4 \pm 0.9$\,yr$^{-1}$ per $10^{10}\,L_{K,\odot}$. This is only indicative, because the two values use different $K$-band luminosities for the galaxy.

\subsection{Spatial Distribution versus the Stellar Bulge}
\label{sec:disc_spatial}

The six novae span projected radii of $1.9$--$8.3$\,kpc from the nucleus
of NGC\,5128 (Table~\ref{tab:declines}). Of these, the three at the largest
projected radii AT\,2025nok, AT\,2025guz, and AT\,2025dhz are also among
the faintest in the sample ($M_\mathrm{peak}=-9.72$, $-8.57$, and $-9.04$
respectively), a pattern plausibly driven by the position-dependent
detection limit shown in Figure~\ref{fig:spatial}: only intrinsically
bright novae are recoverable near the crowded galaxy core
($M_\mathrm{lim}\approx-8.2$), while progressively fainter novae become
detectable further out ($M_\mathrm{lim}\approx-7.0$ in the outer field).

A more quantitative comparison requires simulating the expected
projected distribution under the assumption that nova eruptions trace
the stellar mass.
We used the two-dimensional Gaussian model adopted in Section~\ref{sec:spatial_mc} ($\sigma_a =$ 266\,arcsec, $\sigma_b =$ 208\,arcsec at PA\,$=$ $40\degr$) as a proxy for the stellar body, and asked whether the observed radial distribution of six novae is consistent with being drawn from that model. A one-sample Kolmogorov--Smirnov test of the novae's elliptical radii against the model returns $p = 0.99$, and $p = 0.84$ against the $q$-band light itself (Figure~\ref{fig:light}), indicating no significant inconsistency.

\subsection{Statistical Limitations and Systematic Uncertainties}
\label{sec:disc_limits}

The principal limitation of this work is the small sample size. With only six novae, exact treatment (e.g. \citealt{Gehrels1986}) gives a $1\sigma$ interval of 3.62--9.58 events (2.20--13.06 at 95 per cent). We use these asymmetric limits throughout.

Several systematic uncertainties affect the derived $\nu_K$:

\begin{enumerate}

    \item \textbf{Distance:} The Harris et al. (\citeyear{Harris2010})
    distance modulus has a formal uncertainty of $\pm 0.06$\,mag,
    contributing $\sim 5$ per cent to the uncertainty on $L_K$; this is
    subdominant to the Poisson term and is included in the quoted
    uncertainty on $\nu_K$.

    \item \textbf{Spatial model:} Our two-dimensional Gaussian model
    for the spatial distribution of nova progenitors is an
    approximation. The true distribution follows the three-dimensional
    stellar mass profile projected on the sky; deviations from a Gaussian (e.g. the boxy isophotes of the outer halo or the disk-like morphology of the merger remnant) could shift the inferred intrinsic rate. Varying the Gaussian widths from $180\arcsec$ to $420\arcsec$ changes it by $-9$ to $+10$ per cent (Section~\ref{sec:intrinsic_rate}), well below the Poisson uncertainty.

    \item \textbf{MMRD prior:} The detection efficiency simulation
    couples peak luminosity to $t_2$ through the \citet{DellaValle1995}
    MMRD relation. If the true distribution of nova peak magnitudes in
    NGC\,5128 differs from this relation, for example, if the
    population is dominated by intrinsically fainter novae than
    assumed, the inferred intrinsic rate would be underestimated. The
    log-normal prior on $t_2$ (median 10\,d, $\sigma_{\log} = 0.6$)
    was chosen to be broadly consistent with the M\,31 distribution
    \citep{Shafter2011}; given the similarities in $\nu_K$, this is
    probably a reasonable prior for NGC\,5128 as well. Calibrations based on \textit{Gaia} distances show large scatter about the MMRD \citep{Schaefer2018}, and surveys of M\,31 and M\,87 have found a population of faint, fast novae that lie well below it \citep{Kasliwal2011, Shara2017}. Priors that include more faint novae, for example peak magnitudes drawn independently of $t_2$ from $M_{\rm max} = -7.0 \pm 1.4$\,mag \citep{Schaefer2018}, fainter on average than the MMRD value at our median $t_2$ ($M_{\rm peak} \approx -8.7$ at 10\,d), would lower the detection efficiency and raise $R_{\rm intrinsic}$. In this respect the adopted MMRD prior gives a conservative (low) intrinsic rate.

    \item \textbf{Survey footprint:} The BlackGEM survey monitors the
    central $\sim 8$\,deg$^2$ of NGC\,5128, which encloses virtually
    all of the stellar body at the galaxy's distance. The contribution
    from novae in the outer halo ($r \gtrsim 20$\,kpc) is negligible
    given the steep stellar mass profile.

    \item \textbf{H$\alpha$ in the BG-$q$ band:} The synthetic light curves in Section~\ref{sec:intrinsic_rate} use decline times calibrated in the $V$ band, whereas our detection limits are in the broad BG-$q$ band, in which H$\alpha$ makes novae fade more slowly (Section~\ref{sec:lcs_declines}). The synthetic novae therefore fade slightly too fast, which underestimates the detection efficiency and biases $R_{\rm intrinsic}$ slightly high. In this respect the adopted rate is likely an overestimate, opposite in sign to the effect of the luminosity prior (iii).

    \item \textbf{Detection template:} Using AT\,2024aeql, AT\,2024aifk or AT\,2025nok instead of AT\,2025dhz as the template in Section~\ref{sec:rate} changes $R_{\rm obs}$ by $-27$ to $+13$ per cent. Because $R_{\rm intrinsic}$ is read from the simulation at the observed rate, it and $\nu_K$ change by the same fractions, giving $R_{\rm intrinsic} \approx 21$--32\,yr$^{-1}$. This is smaller than the Poisson uncertainty.
\end{enumerate}

Finally, the spectroscopic completeness is limited: three of the six
novae have no spectra, and for those observed, single-epoch
classifications may not fully capture the spectral evolution.
The spectroscopic incompleteness does not affect the derived nova rate
or $\nu_K$, but it limits the physical interpretation of individual
objects and the comparison of the Cen\,A population with other
galaxies where spectral types are known.

\subsection{Robustness of the results to the small sample}
\label{sec:robust}
Three of the six novae have no spectrum. To test how much our results depend on them, Table~\ref{tab:nsens} gives the rate for $N = 3$--$6$. Even if only the three spectroscopically classified novae are genuine, $\nu_K = 2.8^{+2.8}_{-1.5}$ remains consistent within $1\sigma$ with \citet{Ciardullo1990} and with M\,31. We consider this extreme case unlikely: the peak magnitudes, smooth declines and locations of the three photometric novae all favour a nova origin (Section~\ref{sec:disc_spec}).

The following results are robust to the sample size: (i) $\nu_K$ in NGC\,5128 is comparable to that of M\,31 and to the earlier H$\alpha$-survey value; (ii) the systematic uncertainties from the spatial model and the detection template are smaller than the statistical uncertainty; (iii) none of the six novae is associated with a known globular cluster; (iv) all three spectroscopically observed novae are of Fe\,\textsc{ii} type. The following cannot be established from six novae: any dependence of $\nu_K$ on galaxy colour or Hubble type; the fraction of novae hosted by globular clusters; and the Fe\,\textsc{ii}/He/N ratio, for which three Fe\,\textsc{ii} classifications out of three imply only a $1\sigma$ lower limit of 0.54 on the Fe\,\textsc{ii} fraction. At the present detection rate, continued BlackGEM monitoring will double the sample within about two years.

\begin{table}
\centering
\caption{Nova rates if only $N$ of the six novae are genuine. Uncertainties are $1\sigma$ Poisson limits \citep{Gehrels1986}, read through the simulation curve of Figure~\ref{fig:rate_curve}.}
\label{tab:nsens}
\begin{tabular}{cccc}
\hline
$N$ & $R_{\rm obs}$ (yr$^{-1}$) & $R_{\rm intrinsic}$ (yr$^{-1}$) & $\nu_K$ \\
\hline
6 & $7.9^{+4.7}_{-3.1}$ & $28^{+17}_{-11}$ & $5.5^{+3.3}_{-2.2}$ \\
5 & $6.6^{+4.5}_{-2.8}$ & $24^{+16}_{-10}$ & $4.6^{+3.2}_{-2.0}$ \\
4 & $5.3^{+4.2}_{-2.5}$ & $19^{+15}_{-9}$ & $3.7^{+3.0}_{-1.8}$ \\
3 & $4.0^{+3.8}_{-2.1}$ & $14^{+14}_{-8}$ & $2.8^{+2.8}_{-1.5}$ \\
\hline
\end{tabular}
\end{table}

\section{Conclusions}
\label{sec:conc}
We have presented the discovery and characterisation of six classical
novae in NGC\,5128 AT\,2024aeql, AT\,2024aifk,
AT\,2025dhz, AT\,2025guz, AT\,2025nok, and AT\,2025rza -- identified
through optical monitoring with the BlackGEM telescope array and
independently detected by the GOTO and ATLAS survey facilities. Three of the six have optical spectra and are the first spectroscopically classified novae in NGC\,5128; the other three are identified photometrically. The sample yields the first nova rate for this galaxy from a Monte Carlo detection-efficiency simulation. Our principal findings are as follows.

\begin{enumerate}
    \item \textbf{Photometric properties:}
    Four of the six novae have measured decline times $t_2 = 7.3\pm0.5$ d (AT\,2025nok), $7.9\pm1.4$ d (AT\,2025dhz), $8.7\pm2.7$ d (AT\,2024aeql), and $19.5\pm4.0$ d (AT\,2024aifk),
    spanning the fast and moderately fast speed classes.
    All six light curves are morphologically smooth (class S), with
    peak absolute magnitudes in the range $M_\mathrm{peak} = -10.03$ to $-8.57$.
    The decline rates and luminosities are in qualitative agreement
    with the \citet{DellaValle1995} MMRD relation.

    \item \textbf{Spectroscopic classification:}
    Optical spectra confirm three spectroscopically observed novae
    (AT\,2024aeql, AT\,2025dhz, AT\,2025nok) as Fe\,{\sc ii}-type, with H$\alpha$ ejecta velocities ($v_{\rm ej} \approx {\rm FWHM}/2$) of 699, 744, and 776\,km\,s$^{-1}$, respectively.
    All three are classified on the basis of single-epoch spectra
    obtained within $+1$ to $+3$\,d of discovery.

    \item \textbf{Nova rate:}
    Using a Monte Carlo detection-efficiency simulation applied to
    the BlackGEM survey schedule, we derive a cadence- and
    depth-corrected observed nova rate $R_{\rm obs} =$ $7.9^{+4.7}_{-3.1}$\,yr$^{-1}$ and, after correcting for spatial incompleteness and dust-lane obscuration, an intrinsic rate $R_{\rm intrinsic} \approx$ $28^{+17}_{-11}$\,yr$^{-1}$. The uncertainties are $1\sigma$ Poisson limits; the systematic uncertainties from the spatial model and the choice of detection template are each smaller (Section~\ref{sec:disc_limits}).

    \item \textbf{Luminosity-specific nova rate:}
    Adopting the 2MASS total $K_s$-band luminosity of NGC\,5128
    ($L_K = 5.15 \times 10^{10}\,L_{K,\odot}$), we derive $\nu_K =$ $5.5^{+3.3}_{-2.2}$\,yr$^{-1}$ per $10^{10}\,L_{K,\odot}$. This is consistent at the $1\sigma$ level with the rate measured in M\,31 and broadly consistent with the originally published \citet{Ciardullo1990} result for NGC\,5128 ($\nu_K =$ 4.2\,yr$^{-1}$; see Section~\ref{sec:nuK}; their total rate, $28 \pm 7$\,yr$^{-1}$, equals ours). It falls within $0.7\sigma$ of the M\,87 HST determination
    \citep[$\nu_K = 7.9 \pm 1.2$;][]{Shara2016}.
    NGC\,5128 occupies an intermediate position on the colour--$\nu_K$
    diagram, consistent with its intermediate stellar population
    properties between the M\,31 spiral and the M\,87 giant elliptical.

    \item \textbf{Globular cluster association:}
    Cross-matching against the \citet{Harris2004} and
    \citet{Woodley2010} GC catalogues reveals no positional
    coincidence within $\lesssim 1$\,arcsec for any of the six novae.
    All six are classified as field novae.
    The small sample size precludes a statistical comparison of
    GC-hosted versus field nova rates.

    \item \textbf{Spatial distribution:}
    The six novae are projected at radii of $1.9$--$8.3$\,kpc from the
    nucleus of NGC\,5128, with three within $\approx5$\,kpc and three
    at larger distances (Section~\ref{sec:disc_spatial}).
    A Kolmogorov--Smirnov test returns no significant inconsistency
    with the expected distribution based on the galaxy's stellar
    mass profile.
    No nova is found behind the dust lane, as expected from the
    selection function of optical surveys.
\end{enumerate}

Continued BlackGEM monitoring of NGC\,5128 at its current cadence is expected to detect $\approx$3 novae per year, doubling the sample within about two years and reducing the statistical uncertainty on $\nu_K$ from $\approx$40 to $\approx$30 per cent, and enabling the first precision test of the colour--$\nu_K$ relation in a giant elliptical outside the Virgo Cluster. These six novae establish the observational foundation for future work, providing the first spectroscopically confirmed and efficiency-corrected nova rate in NGC\,5128 since the H$\alpha$ survey of \citet{Ciardullo1990} more than three decades ago.

\section*{Acknowledgements}
M.M.\ acknowledges support from the South African National Research Foundation (NRF) and the South African Astronomical Observatory (SAAO). P.J.G. and M.M. \ acknowledge support from the NRF SARChI Grant No.\ 111692. The BlackGEM array is built and run by a consortium consisting of Radboud University, the Netherlands Research School for Astronomy (NOVA), and KU Leuven, with additional support from Armagh Observatory and Planetarium, Durham University, Hamburg Observatory, Hebrew University, Las Cumbres Observatory, Tel Aviv University, Texas Tech University, Technical University of Denmark, University of California Davis, the University of Barcelona, the University of Manchester, University of Potsdam, the University of Valparaiso, the University of Warwick, and Weizmann Institute of Science. BlackGEM is hosted by the European Southern Observatory at La Silla, Chile.
We thank the GOTO collaboration for their detections and photometry of several of the novae presented here, and the ATLAS team for their detections and for making their forced-photometry service publicly available \citep{2020PASP..132h5002S}. The Gravitational-wave Optical Transient Observer (GOTO) project acknowledges the support of the Monash-Warwick Alliance; University of Warwick; Monash University; University of Sheffield; University of Leicester; Armagh Observatory \& Planetarium; the National Astronomical Research Institute of Thailand (NARIT); Instituto de Astrofísica de Canarias (IAC); University of Portsmouth; University of Turku; University of Birmingham; and the UK Science and Technology Facilities Council (STFC, grant numbers ST/T007184/1, ST/T003103/1 and ST/Z000165/1).
This paper makes use of publicly available classification spectra retrieved from the TNS. The classification spectra of AT\,2024aeql and AT\,2025nok were obtained through the ePESSTO$+$ programme \citep{Smartt2015,Vassallo2024,Pessi2025} using EFOSC2 on the ESO New Technology Telescope, and we thank the ePESSTO$+$ collaboration for making these public. The classification spectrum of AT\,2025dhz was obtained by \citet{2025TNSCR.905....1C} with the Goodman High Throughput Spectrograph on the Southern Astrophysical Research (SOAR) telescope, a joint project of the Minist\'{e}rio da Ci\^{e}ncia, Tecnologia e Inova\c{c}\~{o}es (MCTI/LNA) do Brasil, the US National Science Foundation's NOIRLab, the University of North Carolina at Chapel Hill (UNC), and Michigan State University (MSU).
This work made use of \textsc{Astropy} \citep{astropy2013, astropy2018}, \textsc{NumPy} \citep{numpy2020}, \textsc{Matplotlib} \citep{matplotlib2007}, and the NASA Astrophysics Data System (ADS).

\section*{Data Availability}

The BlackGEM and GOTO photometric light curves presented in this paper will
be made available by the corresponding author upon request. ATLAS forced photometry is publicly available via the ATLAS Forced
Photometry Server \citep[\url{https://fallingstar-data.com/forcedphot/};][]{2020PASP..132h5002S}.
All three spectra analysed in this work (AT\,2024aeql, AT\,2025dhz, and
AT\,2025nok) are publicly available as classification spectra on the
Transient Name Server (\url{https://www.wis-tns.org}). AT\,2024aeql and
AT\,2025nok were obtained through the ePESSTO$+$ programme and are also
archived via the ESO Science Archive Facility
(\url{https://www.eso.org/sci/observing/phase3/p3applettags.html});
AT\,2025dhz was obtained and classified by \citet{2025TNSCR.905....1C} using the
SOAR telescope.

\bibliographystyle{mnras}
\bibliography{references-3}

\end{document}